%% file: main.tex
\documentclass[
  aps,
  prd,
  twocolumn,
  superscriptaddress,
  amsmath,
  amssymb,
  nofootinbib,
  floatfix,
  secnumarabic
]{revtex4-2}
\usepackage{mathtools}
\usepackage{hyperref}
\usepackage{cleveref}
\usepackage{graphicx}
\allowdisplaybreaks

\usepackage{xcolor}



\makeatletter
\newcommand{\leftalignshortcaption}{%
  \long\def\@makecaption##1##2{%
    \par
    \vskip\abovecaptionskip
    \begingroup
     \small\rmfamily
     \sbox\@tempboxa{\let\\\heading@cr\@make@capt@title{##1}{##2}}%
     \@ifdim{\wd\@tempboxa >\hsize}{%
      \begingroup
       \samepage\flushing\let\footnote\@footnotemark@gobble
       \@make@capt@title{##1}{##2}\par
      \endgroup
     }{%
      \global\@minipagefalse
      \hb@xt@\hsize{\unhbox\@tempboxa\hfil}%
     }%
    \endgroup
    \vskip\belowcaptionskip
  }%
}
\makeatother
\usepackage{nicematrix}

\crefname{figure}{Fig.}{Figs.}
\Crefname{figure}{Figure}{Figures}
\crefname{equation}{Eq.}{Eqs.}
\Crefname{equation}{Equation}{Equations}
\crefname{table}{Table}{Tables}
\Crefname{table}{Table}{Tables}
\crefname{section}{Sec.}{Secs.}
\Crefname{section}{Section}{Sections}
\crefname{footnote}{footnote}{footnotes}
\Crefname{footnote}{Footnote}{Footnotes}
\crefname{appendix}{Appendix}{Appendices}
\Crefname{appendix}{Appendix}{Appendices}

\makeatletter
\let\saved@appendix\appendix
\def\appendixnum@fix{%
  \def\thesubsection{\thesection.\arabic{subsection}}%
  \def\thesubsubsection{\thesubsection.\arabic{subsubsection}}%
}
\renewcommand\appendix{\@ifstar{\saved@appendix*\appendixnum@fix}{\saved@appendix\appendixnum@fix}}
\makeatother

\usepackage{iftex}
\ifLuaTeX
  \usepackage{luatexja}
\fi
\makeatletter
\AtBeginDocument{%
  \@ifpackageloaded{lltjp-array}{%
    \makeatletter
    \patchcmd{\@tabular}{\col@sep\tabcolsep}%
      {\col@sep\tabcolsep \let\@acoll\@tabacoll \let\@acolr\@tabacolr \let\@acol\@tabacol}%
      {}{}%
    \makeatother
  }{}%
}
\makeatother
\begin{document}

\title{Systematic Analysis of Universal Relations among Spin-Induced Multipole Moments and Tidal Deformabilities in Neutron Stars and Quark Stars}

\author{Hayato Miyazono}
\affiliation{Center for Gravitational Physics and Quantum Information, Yukawa Institute for Theoretical Physics, Kyoto University, Kyoto 606-8502, Japan}

\author{Koutarou Kyutoku}
\affiliation{Department of Physics, Graduate School of Science, Chiba University, Chiba 263-8522, Japan}
\affiliation{Interdisciplinary Theoretical and Mathematical Sciences Program (iTHEMS), RIKEN, Wako, Saitama 351-0198, Japan}

\author{Kent Yagi}
\affiliation{Department of Physics, University of Virginia, Charlottesville, Virginia 22904-4714, USA}
\begin{abstract}
Constraining the nuclear matter equation of state relies on estimating the leading-order, $\ell=2$ tidal deformability from binary-neutron-star gravitational-wave observations, where $\ell$ denotes the multipole order.
Fully exploiting the sensitivity of future detectors will require incorporating higher-order tidal deformabilities, such as $\ell=3$ and $4$, as well as spin-induced multipole moments beyond the quadrupole into template waveforms.
These additional parameters can be efficiently modeled using equation-of-state-insensitive universal relations, which express them as functions of other parameters.
In this study, we systematically derive 110 universal relations among 11 parameters, including leading and higher-order electric- and magnetic-type spin-induced multipole moments and tidal deformabilities, for four hadronic and three quark equations of state.
The maximum fractional difference due to the equation-of-state variations is only $1\%$--$2\%$ for some of these relations.
We find that diagonal relations, i.e., relations between two quantities of the same $\ell$, are frequently the more universal ones.
To support numerical results obtained in full general relativity and with tabulated equations of state, we derive analytic expressions for spin-induced multipole moments and tidal deformabilities in the Newtonian limit of the generalized Tolman model.
These analytic results reproduce the overall trends of numerical results, at least for the range of $\ell$ relevant to foreseeable astrophysical applications.
The universal relations derived here will be useful for accurate parameter estimation in future gravitational-wave data analysis.
\end{abstract}

\maketitle

\tableofcontents

\section{Introduction}

The behavior of the nuclear force at several times the nuclear saturation density is encoded in the relation between the pressure and the energy density, i.e., the equation of state.
However, accessing this regime remains challenging for both \emph{ab initio} numerical calculations and terrestrial experiments.
Currently, equations of state constructed with different schemes predict different behaviors. To reveal the nature of supranuclear-density matter, neutron stars serve as natural laboratories, because their macroscopic properties are determined by the equation of state \cite{Ozel2016-tf,Chatziioannou2024-rd}.

Gravitational waves from binary neutron stars enable us to probe matter at high density through various tidal deformabilities and spin-induced multipole moments (we refer to the latter as spin multipoles hereafter).
They include electric-type tidal deformabilities $\lambda_\ell$, magnetic-type tidal deformabilities $\sigma_\ell$, electric-type spin multipoles $M_\ell$, and magnetic-type spin multipoles $S_\ell$, where $\ell$ is the order of the multipoles. In particular, the quadrupolar electric-type tidal deformability $\lambda_2$ dominantly affects the orbital dynamics and emitted gravitational waveform through a mass-weighted combination of the two stars' values, $\tilde\lambda_2$~\cite{Flanagan2007-qb}\footnote{In the literature, the dimensionless tidal deformability is usually denoted by $\Lambda$, and its mass-weighted combination by $\tilde\Lambda$. Because we use an overbar to denote dimensionless quantities in this paper, we use $\overline{\lambda}_2$ for the dimensionless quadrupolar tidal deformability and $\tilde \lambda_2$ for the corresponding mass-weighted combination.
}. This quantity has been estimated with a statistical error of $\mathcal{O}(100\%)$ in the binary-neutron-star merger GW170817 using template waveforms that incorporate not only $\lambda_2$ but also the spin quadrupole $M_2$ (see below)~\cite{The-LIGO-Scientific-Collaboration2019-vd,De2018-rr,Narikawa2019-hi}.
Although this measurement ruled out some stiff equations of state~\cite{The-LIGO-Scientific-Collaboration2018-rw,Annala2018-sa},
a wide range of equations of state remains indistinguishable due to large statistical uncertainties.
With anticipated order-of-magnitude improvements in detector sensitivity over the next decade, the statistical uncertainty of $\tilde\lambda_2$
is expected to decrease to $\mathcal{O}(10\%)$, allowing the equation of state to be constrained further~\cite{Abac2026-lc,Landry2022-by,Iacovelli2023-jy,Evans2021-fn,Ackley2020-xi}.

Accurate measurement of $\tilde\lambda_2$ will likely be realized only with template waveforms that incorporate
higher-order tidal deformabilities as well as higher-order spin multipoles.
For observations with LIGO Voyager- or A\#-class sensitivities, the contribution of $\lambda_3$ to the gravitational-wave phase may become statistically relevant~\cite{Yagi2013-af,Godzieba2020-sh}.
Although the effect of $\lambda_4$ is smaller, it can still be non-negligible at sufficiently high signal-to-noise ratios, particularly in binaries containing low-mass neutron stars~\cite{Yagi2013-af,Godzieba2020-sh}.
In the same sensitivity regime, $S_3$ and $M_4$ may also become non-negligible for neutron stars with a dimensionless spin parameter $\chi \gtrsim 0.1$~\cite{Haberland2025-ll,Kuan2025-yq}. It is also possible that $\sigma_\ell$ will play a role.
Therefore, neglecting these terms would introduce systematic errors on source parameters.
However, treating these higher-order quantities as independent parameters in gravitational-wave data analysis introduces correlations with other parameters such as $\lambda_2$.
The resulting degeneracies may prevent us from reaching the target statistical error of $\mathcal{O}(10\%)$ for $\tilde\lambda_2$.

Equation-of-state-insensitive universal relations provide us with an efficient strategy to break such parameter degeneracies without expanding the dimensionality of the parameter space. An example of such relations is the ``$I$-Love-$Q$'' relation \cite{Yagi2013-pz,Yagi2013-science}, in which the moment of inertia $I$, $\lambda_2$, and $M_2$ (also expressed as $Q$ in the literature) can be expressed as functions of one another to an accuracy of $\mathcal{O}(1\%)$, irrespective of the equation of state, once they are normalized appropriately by the stellar mass and spin.
Among these, the $\overline M_2=\overline M_2(\overline \lambda_2)$ relation
(see~\cref{section:results_and_discussions} for the normalization)
has been used in analyzing the data for the binary-neutron-star merger GW170817~\cite{The-LIGO-Scientific-Collaboration2019-vd}.
Some subsequent analyses of GW170817 \cite{The-LIGO-Scientific-Collaboration2018-rw,Pradhan2023-sa}\footnote{Some analyses parametrize the equation of state itself with multiple (four or more) parameters and directly estimate these equation-of-state parameters instead of the tidal deformability from gravitational-wave observations~\cite{The-LIGO-Scientific-Collaboration2018-rw}.
The $\overline M_2=\overline M_2(\overline\lambda_2)$ relation was employed even in this type of analysis.} have adopted other universal relations like binary Love relations between two tidal parameters~\cite{Yagi2015-dl,Yagi2016-eq} and $f$-Love relations between the $f$-mode oscillation frequency and the tidal deformability~\cite{Chan2014-bp}.
It is notable that the $f$-Love relations are found to be more universal for ``diagonal'' pairs, i.e., those with the same order $\ell$.
The universal relations involving the quadrupolar magnetic-type tidal deformability $\sigma_2$ have also been studied~\cite{Yagi2013-af}.

Universal relations among higher-order tidal deformabilities \cite{Yagi2013-af,Pani2015-bq} and spin multipoles \cite{Pappas2013-wh,Chatziioannou2014-ws,Yagi2014-yb} have thus far been studied only partially.
Moreover, their maximum fractional differences are as large as $10\%$--$20\%$, leaving room for improvement before these relations can be incorporated into actual gravitational-wave data analysis. These relations could become useful probes of universality. For example, we can test whether diagonal relations give smaller maximum fractional differences than off-diagonal ones for a wide variety of quantities.

In this study,
we systematically investigate universal relations among higher-order spin multipoles and tidal deformabilities, assuming slow rotation and weak tidal deformation~\cite{Yagi2013-pz,Yagi2013-af,Yagi2014-yb}.
We focus on the maximum fractional differences of various universal relations, as well as the trends with respect to the variation of multipole orders.
Furthermore, to support the results of our numerical computations,
we analytically calculate the relations among higher-order spin multipoles and tidal deformabilities in the Newtonian limit assuming a specific stellar structure model, namely the generalized Tolman model~\cite{Chan2014-bp,Lai1993-cy,Stein2013-rk,Chatziioannou2014-ws}.
We then examine the behaviors of the maximum fractional differences.

This paper is organized as follows.
In \cref{sec:multipole_tidal_calc}, we review methods for calculating spin multipoles and tidal deformabilities.
In \cref{section:results_and_discussions}, after presenting tidal deformabilities with $\ell=2$, $3$, and $4$, we systematically assess the universal relations among spin multipoles, tidal deformabilities, and other parameters by evaluating their maximum fractional differences. We also explain some aspects of the observed trends in terms of the compactness dependence of each quantity.
In \cref{sec:analytic_understanding}, we analytically calculate the relations among higher-order spin multipoles and tidal deformabilities in the Newtonian limit of the generalized Tolman model and clarify the underlying trends of the maximum fractional differences.
We summarize our results in \cref{sec:conclusion}. Throughout this paper, geometrized units ($c = G = 1$) are adopted, and Greek indices $\alpha$ and $\beta$ denote spacetime indices.

\section{
Framework for computing spin multipoles and tidal deformabilities}
\label{sec:multipole_tidal_calc}

In this section, we review how to compute the spin multipoles and tidal deformabilities.
We first describe how to construct a static and spherically symmetric background spacetime. We next introduce rotational and tidal deformation to the background configuration as small perturbations.

\subsection{Background}
\label{sec:background_metric}

The background configuration is given by a static and spherically symmetric star (e.g., Ref.~\cite{Landau1975-wj}). The metric is taken to be
\begin{equation}
ds^2_{\text{(bg)}} = -e^{{\nu}(r)} dt^2 + e^{{\lambda}(r)} dr^2 + r^2 (d\theta^2 + \sin^2 \theta d\phi^2),
\end{equation}
 where (bg) stands for ``background''.
The matter is modeled as a perfect fluid with the energy-momentum tensor
\begin{equation}
T^{\alpha \beta}_{\text{(bg)}} = (e+P)u^\alpha u^\beta + Pg^{\alpha \beta}.
\end{equation}
Here, $e$ and $P$ are the energy density and the pressure, respectively, and $u^\alpha$ is the four-velocity of the fluid.
The normalization condition $u^\alpha u_\alpha = -1$ gives $u^\alpha = (e^{-\nu(r)/2}, 0, 0, 0)$.

\begin{figure}[tbp]
  \centering
  \includegraphics[width=\linewidth]{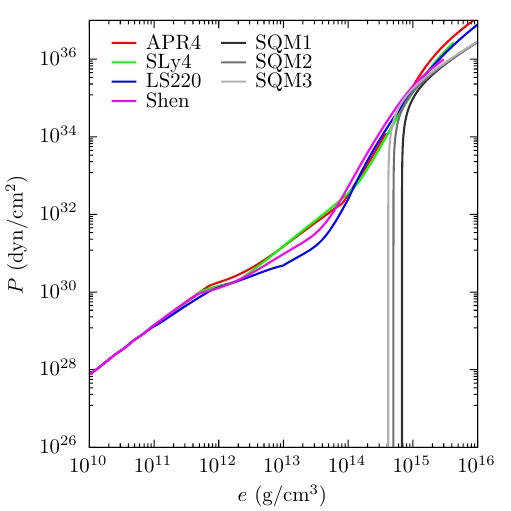}
  \caption{The pressure $P$ as a function of energy density $e$ for each equation of state adopted in this work.
   For SQM, the pressure vanishes at $e \approx 4\times10^{14}$--$7\times10^{14}\,\mathrm{g\,cm^{-3}}$.}
  \label{fig:P_for_each_EoS}
\end{figure}

The pressure and energy density of the stellar material at zero temperature are related through the equation of state
\begin{equation}
\label{eq:EoS}
P=P(e).
\end{equation}
The assumption of zero temperature is appropriate for neutron stars except for newly born or post-merger ones,
because the Fermi temperature of neutron star matter
($T_F \sim 10^{12}~\mathrm{K}$, corresponding to the Fermi energy of $\sim 10^2~\mathrm{MeV}$)
far exceeds the interior temperature of $10^6$--$10^9~\mathrm{K}$,
and the matter is therefore strongly degenerate~\cite{Haensel2006-pz}.
Specifically, we consider four hadronic equations of state
(APR4~\cite{Akmal1998-zi}, SLy4~\cite{Douchin2001-oa}, LS220~\cite{Lattimer1991-pg}, Shen~\cite{Shen1998-wu,Shen1998-ja})
and three quark matter equations of state
(SQM1, SQM2, SQM3~\cite{Peng2000-av}).
We present these equations of state  in~\cref{fig:P_for_each_EoS}.

\begin{figure}[tbp]
  \centering
  \includegraphics[width=\linewidth]{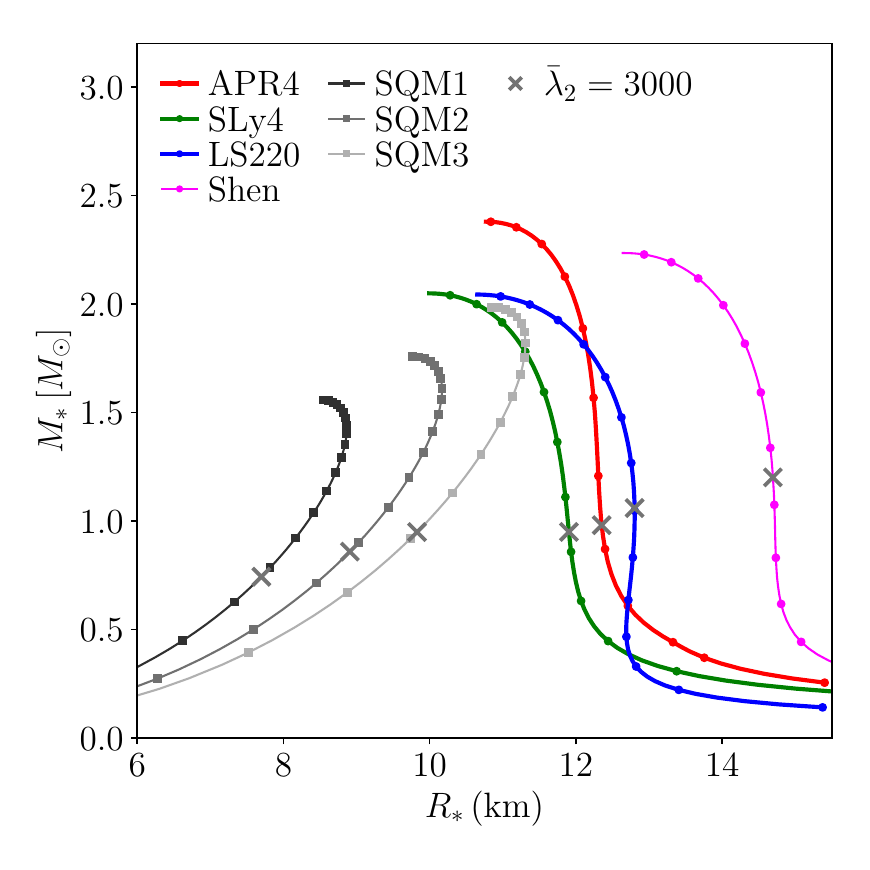}
  \caption{Stellar mass--radius relation for each equation of state adopted in this work. Each dot corresponds to a stellar model with a central density sampled uniformly in logarithmic space. The gray cross on each curve indicates the point at which the dimensionless
  tidal deformability $\overline{\lambda}_2 \coloneq \lambda_2/M_*^5$ equals 3000 (\cref{sec:UR_various_params}). We only use stars with $\overline{\lambda}_2 < 3000$ for constructing universal relations in \cref{section:results_and_discussions}.
}
  \label{fig:M-R_for_each_EoS}
\end{figure}

The basic equations for background variables are
\begin{align}
\label{eq:EoC}
\frac{d{M}}{dr} &= 4\pi r^2 e, \\
\frac{dP}{dr} &= -(e+P)\frac{1}{2} \frac{d {\nu}}{dr} =-\frac{(e+P)({M}+4\pi r^3 P)}{r(r-2{M})},\label{eq:TOV}
\end{align}
where we define $M(r) \coloneqq (r/2)  [1-e^{-\lambda (r)}]$.
The surface of the star is defined as the radius $R_*$ at which $P(R_*)=0$.
We define $M_* \coloneq {M}(R_*)$ as the stellar mass without incorporating spin corrections.
The initial conditions for \cref{eq:EoC,eq:TOV} are determined by the regularity at the stellar center as
$M(r\to 0) = 4\pi r^3 e_c/3 + \mathcal{O}(r^5)$ and $P(r\to 0) = P(e_c) + \mathcal{O}(r^2)$, where the central energy density $e_c$ parametrizes a stellar model.
Hereafter, values at the stellar center are denoted by the subscript $c$.
The mass--radius ($M_*$--$R_*$) relation for each equation of state is shown in \cref{fig:M-R_for_each_EoS}.

\subsection{Rotational perturbation: moment of inertia and spin multipoles}
\label{section:spin_perturbation}

We next describe how to derive the electric-type spin multipole $M_\ell$ and the magnetic-type spin multipole $S_\ell$ along with the moment of inertia $I$. We assume slow rotation throughout this study and restrict our attention to $M_2$, $S_3$, and $M_4$. Details of the formulation are given in Refs.~\cite{Hartle1967-gx,Yagi2013-pz,Benhar2005-vm,Yagi2014-yb,Conde-Ocazionez2025-mg}.%

To compute the moment of inertia, we solve for $\omega_{11}$, which appears in the $(t,\phi)$ component of the metric perturbation at first order in spin.
This variable is governed by
\begin{equation}
\label{formula:omegaODE}
\frac{d^2 \omega_{11}}{d r^2}+4 \frac{1-\pi r^2(e+P) e^\lambda}{r} \frac{d \omega_{11}}{d r}-16 \pi(e+P) e^\lambda \omega_{11}=0,
\end{equation}
where the regularity condition requires $\omega_{11}(r\to 0) = C_{11}^{\mathrm{int}} \left[1 + 8\pi (e_c+P_c) r^2/5\right] + \mathcal{O}(r^4)$.
Since this equation is linear, the coefficient $C_{11}^{\mathrm{int}}$
can be chosen arbitrarily when the integration is performed.
The interior solution for this variable is matched to the exterior one at the stellar surface $r=R_*$:
\begin{equation}
  \label{omegastar_appendix}
\omega_{11}(R_*) = \Omega_* - \frac{2 J_*}{R_*^3}.
\end{equation}
Here, $J_*$ is the magnitude of the spin angular momentum of the star to  leading order in spin, and $\Omega_*$ is the spin angular velocity of the star. Actual computations are performed by normalizing the variable as
$\omega_{11}/\Omega_*$. The moment of inertia is defined by $I \coloneq J_*/\Omega_*$.

For the electric-type quadrupole moment ($\ell=2$), we solve the coupled differential equations for $h_{22}$ and $v_{22}$, which are combinations of the $\ell=2$ parts of the $(t,t)$ and $(r,r)$ components of the second-order-in-spin metric perturbation:
\begin{widetext}
\begin{align}
\frac{d h_{22}}{dr}={}&
\biggl\{
-\frac{d\nu}{dr}+\frac{r}{(r-2M)(d\nu/dr)}\left[8\pi(e+P)-\frac{4M}{r^3}\right]\biggr\}h_{22}
-\frac{4v_{22}}{r(r-2M)(d\nu/dr)} \notag \\*
&+\frac16\left[\frac12 r\frac{d\nu}{dr}-\frac1{(r-2M)(d\nu/dr)}\right]r^3j^2
\left(\frac{d\omega_{11}}{dr}\right)^2
-\frac13\left[\frac12 r\frac{d\nu}{dr}+\frac1{(r-2M)(d\nu/dr)}\right]r^2\frac{d(j^2)}{dr}\,
\omega_{11}^2 , \label{formula:h2} \\[1em]
\frac{dv_{22}}{dr}={}&-\frac{d\nu}{dr}h_{22}
+\left(\frac1r+\frac12\frac{d\nu}{dr}\right)\biggl[-\frac13 r^3\frac{d(j^2)}{dr}\,\omega_{11}^2
+\frac16j^2r^4\left(\frac{d\omega_{11}}{dr}\right)^2
\biggr]. \label{formula:v22}
\end{align}
\end{widetext}
Here, $j(r) \coloneq e^{-\nu(r)/2}\sqrt{1-2M(r)/r}$, and the regularity conditions are $h_{22}(r\to 0) = C_{22}^{\mathrm{int}} r^2+\mathcal{O}(r^4)$ and $v_{22}(r\to 0) = B r^4+\mathcal{O}(r^6)$.
The coefficient $B$ is related to $C_{22}^{\mathrm{int}}$ as
\begin{equation}
  \label{B_of_vini}
\frac{2\pi}{3}(e_c+ 3P_c)C_{22}^{\mathrm{int}} + B- \frac{2\pi}{3}(e_c+ P_c) (C_{11}^{\mathrm{int}})^2 e^{-\nu_c} =0.
\end{equation}
These variables are matched to the external solution at $r=R_*$, which is a linear combination of homogeneous ($\mathrm{H}$) and particular ($\mathrm{P}$) solutions:
\begin{align}
h_{22}^{\mathrm{ext}}(r) &= C_{22}^{\mathrm{ext}} h_{22}^{\mathrm{ext},\mathrm{H}} + h_{22}^{\mathrm{ext},\mathrm{P}} \notag\\*
&=C_{22}^{\mathrm{ext}} Q_2^2\!\left(\zeta \right) + \frac{J_*^2}{r^4} \left( \frac{r}{M_*}+1\right), \label{h_22vstar_h}\\
v_{22}^{\mathrm{ext}}(r) &= C_{22}^{\mathrm{ext}} v_{22}^{\mathrm{ext},\mathrm{H}} + v_{22}^{\mathrm{ext},\mathrm{P}} \notag\\*
&= \frac{2 C_{22}^{\mathrm{ext}} M_*}{\sqrt{r(r-2M_*)}}Q_2^1\!\left(\zeta \right) -\frac{J_*^2}{r^4}, \label{h_22vstar_v}
\end{align}
where $\zeta \coloneq (r/M_*)-1$ and
$Q_\ell^m$ is the associated Legendre function of the second kind.
Again, we use normalized variables $h_{22}/\Omega_*^2$ and $v_{22}/\Omega_*^2 $ when solving Eqs.~\eqref{formula:h2} and~\eqref{formula:v22} numerically.

Spin multipoles can be expressed using the coefficients in exterior solutions such as \cref{h_22vstar_h,h_22vstar_v}~\cite{Hartle1967-gx,Hartle1968-fl}:%
\begin{align}
M_0 & = M_*+\mathcal{O}(\Omega_*^2), \label{formula:moments_and_Cext_M0}\\
S_1 & = J_*  +\mathcal{O}(\Omega_*^3), \label{formula:moments_and_Cext_S1}\\
M_2 & = - \left(\frac{J_*^2}{M_*} +\frac{8}{5} M_*^3C_{22}^{\mathrm{ext}}\right)+\mathcal{O}(\Omega_*^4). \label{formula:moments_and_Cext_M2}
\end{align}
In this study, we keep only the leading term in the slow-rotation expansion for each spin multipole for simplicity
and leave accounting for higher-order corrections to future work.
The equations for $S_3$ and $M_4$ are lengthy and presented in \cref{appendix_spin_order34}.

\subsection{Tidal perturbation: tidal deformabilities}
\label{section:tidalell}

We finally explain how to compute the tidal deformabilities. In this study, we consider both the electric-type tidal deformability $\lambda_\ell$ and the magnetic-type tidal deformability $\sigma_\ell$.
Details of the formulation are given in Refs.~\cite{Postnikov2010-me,Hinderer2008-zf,Damour2009-ic,Binnington2009-as}.

The $\ell$-th electric-type tidal perturbation is described by the logarithmic derivative of the $(t,t)$-component of the metric perturbation $y^{\text{(e)}}_\ell$,
which obeys
\begin{equation}
\label{eq:y_ell_tidODE_electric}
\begin{split}
0={}&
r \frac{d y^{\text{(e)}}_\ell}{dr}
+\bigl(y^{\text{(e)}}_\ell\bigr)^2
+y^{\text{(e)}}_\ell e^\lambda
\left[1+4\pi r^2(P-e)\right] \\
&-r^2\Biggl\{
\frac{\ell(\ell+1)e^\lambda}{r^2}
-4\pi e^\lambda
\Bigl[
5e+9P+(e+P)\frac{de}{dP}
\Bigr] \\
&\hspace{3.8em}
+\left(\frac{d\nu}{dr}\right)^2
\Biggr\},
\end{split}
\end{equation}
with the regularity condition $y^{\text{(e)}}_\ell(r\to 0) = \ell+\mathcal{O}(r^2)$.
The electric-type tidal deformability $\lambda_\ell$ is given by
\begin{equation}
\label{eq:lambda_ell_rel}
\lambda_\ell =
\left.
-\frac{M_*^{2\ell+1}}{(2\ell-1)!!} \frac{\hat{P}_\ell^{2\prime}(\zeta)-Cy^{\text{(e)}}_{\ell}\hat{P}_\ell^2(\zeta)}{\hat{Q}_\ell^{2\prime}(\zeta)-Cy^{\text{(e)}}_{\ell}\hat{Q}_\ell^2(\zeta)}
\right|_{r=R_*},
\end{equation}
where $C \coloneq M_*/R_*$ is the stellar compactness,
$\hat P_{\ell }^2(\zeta)$ and $\hat Q_{\ell }^2(\zeta)$ are the associated Legendre functions of the first and second kinds normalized so that $\hat{P}^2_{\ell}\simeq \zeta^\ell$ and $\hat{Q}^2_{\ell} \simeq 1/\zeta^{\ell+1}$ when $\zeta \to\infty$,
respectively.
The prime indicates differentiation with respect to $\zeta$.
Care is needed when the equation of state has a density discontinuity, like SQM, because \cref{eq:y_ell_tidODE_electric} develops a singular point.
To account for this on $y^\text{(e)}_\ell$ in Eq.~\eqref{eq:lambda_ell_rel}, the finite jump
\begin{equation}
\label{dens_discont}
\begin{split}
\Delta y^\text{(e)}_\ell &= -\Delta e \left( \frac{dP}{dr} \right)^{-1} 4\pi R_* e^{{\lambda}(R_*)}e(R_*)\\
&= -\lim_{\eta \to 0^+} \frac{e(R_*-\eta)}{M_*/(4\pi R_*^3)}
\end{split}
\end{equation}
must be added to $y^{\text{(e)}}_{\ell}$ at the stellar surface obtained from the interior solution~\cite{Postnikov2010-me}, where $\Delta A=\lim_{\eta \to 0^+} [A(R_*+\eta)-A(R_*-\eta)]$.

Similarly, the $\ell$-th magnetic-type tidal perturbation is governed by another logarithmic derivative of a combination of perturbed metric derivatives, $y^{\text{(m)}}_\ell$. This quantity obeys~\cite{Damour2009-ic}%
\footnote{
  Binnington and Poisson~\cite{Binnington2009-as} derived a similar master equation for the magnetic-type tidal deformability, but their equation differs from that of Damour and Nagar~\cite{Damour2009-ic} adopted here. Later, Refs.~\cite{Landry2015-ia,Pani2018-uq} concluded that this difference originated from different assumptions on the matter: Binnington and Poisson~\cite{Binnington2009-as} assumed a strictly static fluid, while Damour and Nagar~\cite{Damour2009-ic} assumed an irrotational fluid with nonvanishing velocity. We adopt the latter because the irrotational condition is more realistic for neutron stars in binary systems~\cite{Bildsten1992-ti,Kochanek1992-cb}.
}
\begin{equation}
\label{eq:y_ell_tidODE_magnetic}
\begin{split}
0={}&
r\frac{d y^{\text{(m)}}_\ell}{dr}
+\bigl(y^{\text{(m)}}_\ell\bigr)^2
-y^{\text{(m)}}_\ell \\
&+y^{\text{(m)}}_\ell e^\lambda
\left[\frac{2M}{r}+4\pi r^2(P-e)\right] \\
&-e^\lambda
\left[\ell(\ell+1)-\frac{6M}{r}
+4\pi r^2(e-P)\right],
\end{split}
\end{equation}
with the regularity condition $y^{\text{(m)}}_\ell(r\to 0) = \ell+1 + \mathcal{O}(r^2)$.
The magnetic-type tidal deformability $\sigma_\ell$ is obtained as
\begin{equation}
  \label{eq:sigma_y_numerical}
\sigma_\ell = -\frac{(\ell-1) M_*^{2\ell+1}}{4(\ell+2)(2\ell-1)!!}
\left.\frac{\psi'_{P\ell}(\hat{r})-C y^{\text{(m)}}_{\ell}\psi_{P\ell}(\hat{r})}{\psi'_{Q\ell}(\hat{r})-C y^{\text{(m)}}_{\ell}\psi_{Q\ell}(\hat{r})}\right|_{r=R_*},
\end{equation}
where $\hat{r} \coloneq r/M_*$ and the prime denotes differentiation with respect to $\hat{r}$.
The functions $\psi_{P\ell}(\hat{r})$ and $\psi_{Q\ell}(\hat{r})$ are the homogeneous solutions for the perturbed metric. Explicit forms of these solutions and $\sigma_\ell$ are presented for $\ell=2$, $3$ and $4$ in \cref{appendix_tidal_mags}, together with the general forms of $\psi_{P\ell}$ and $\psi_{Q\ell}$ in terms of hypergeometric functions for arbitrary integer $\ell \geq 2$, from which $\sigma_\ell$ can be computed for any $\ell$.
Unlike the electric-type perturbation, the governing differential equation does not develop a singular point even in the presence of a density discontinuity. Therefore, no jump correction is required on $y^{\text{(m)}}_{\ell}$.

\begin{figure*}[tbp]
  \centering
  \includegraphics[width=\linewidth]{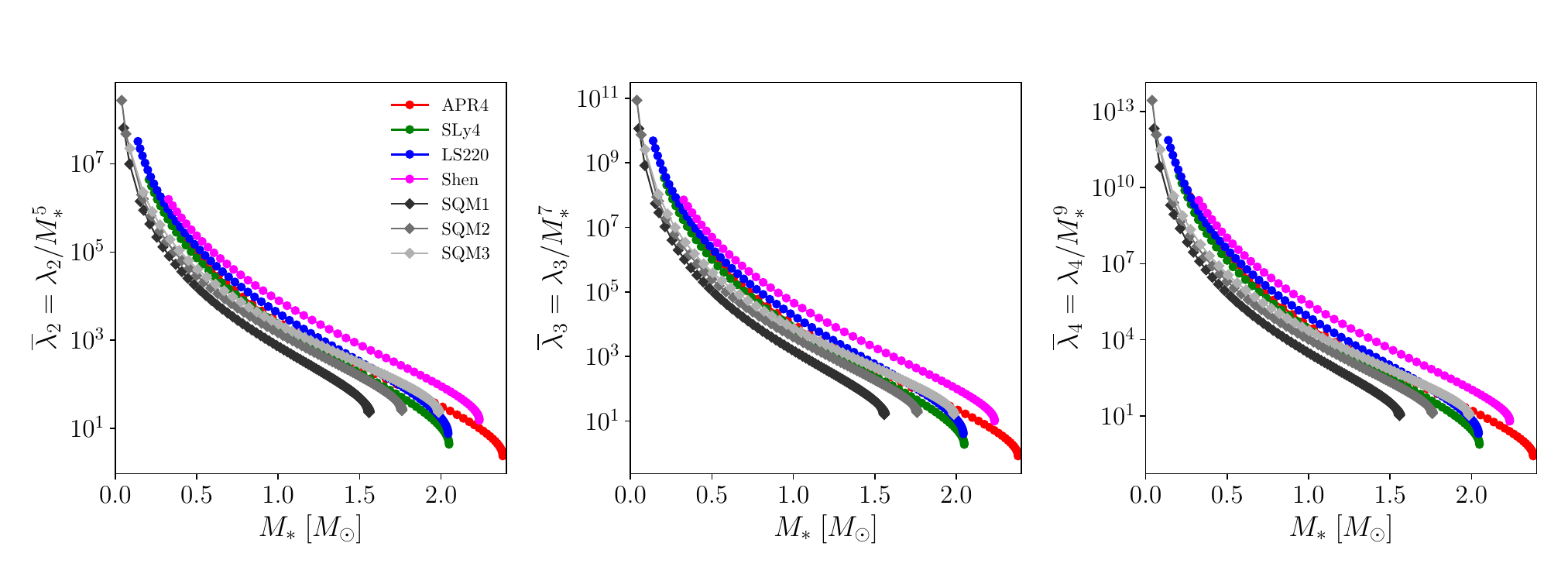}
  \caption{Dimensionless electric-type tidal deformability $\overline{\lambda}_\ell$ for $\ell=2,3$ and $4$ as a function of stellar mass $M_*$ [$M_\odot$] for all the equations of state studied in this paper. All the curves at each $\ell$ share a common overall trend.
   }
  \label{fig:M_vs_lambda_ell}
\end{figure*}

\begin{figure*}[tbp]
  \centering
  \includegraphics[width=\linewidth]{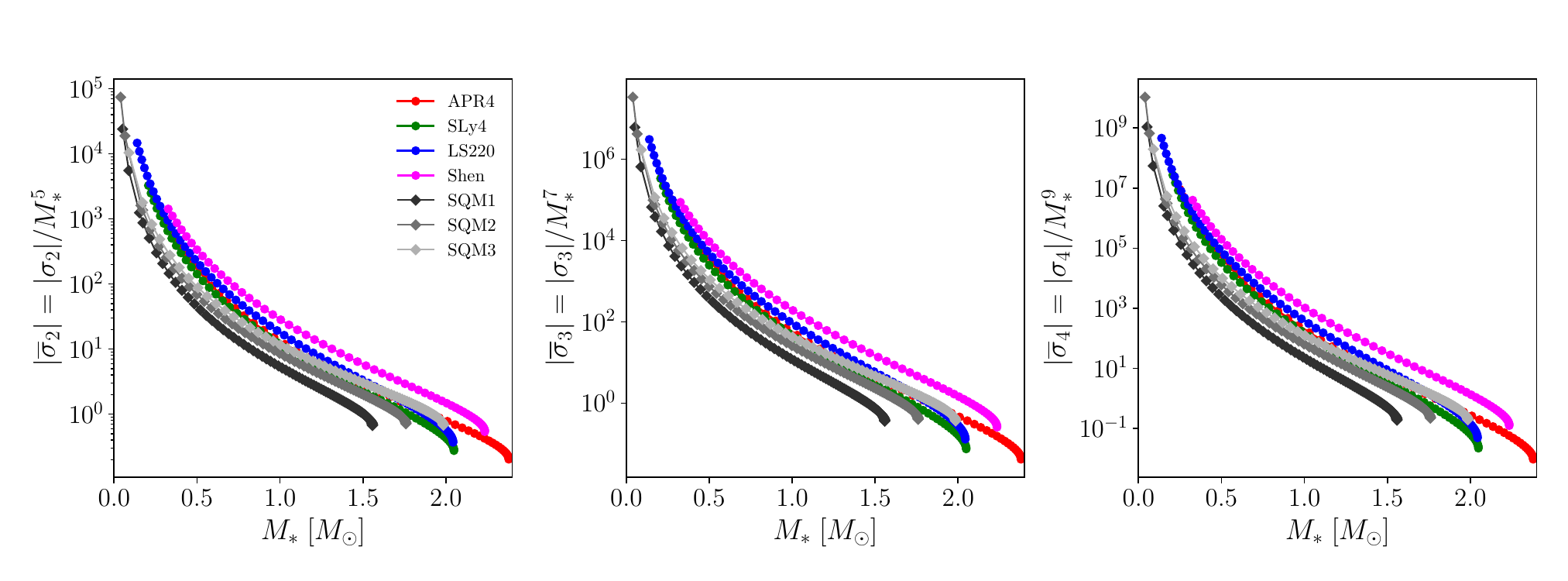}
  \caption{Same as \cref{fig:M_vs_lambda_ell}, but for the absolute value of the dimensionless magnetic-type tidal deformability $|\overline{\sigma}_\ell|$. All the values of $\overline{\sigma}_\ell$ are negative. Like \cref{fig:M_vs_lambda_ell}, all curves at each $\ell$ share a common overall trend.
  }
  \label{fig:M_vs_sigma_ell}
\end{figure*}

\section{Numerical results and universal relations}
\label{section:results_and_discussions}

In this section, we present our main results: universal relations obtained from numerical computations with hadronic and quark equations of state.
We first study the properties of higher-order tidal deformabilities and their corresponding tidal Love numbers in \cref{sec:values_lambda_sigma}, where those for magnetic types have not been discussed in detail in the literature.
Next, we show universal relations among various parameters in \cref{sec:UR_various_params}.
Finally, we explain the trends in their maximum fractional differences through the dependence of various parameters on compactness in \cref{Partial_Explanation_by_order_of_C}.

\begin{figure*}[tbp]
  \centering
  \includegraphics[width=\linewidth]{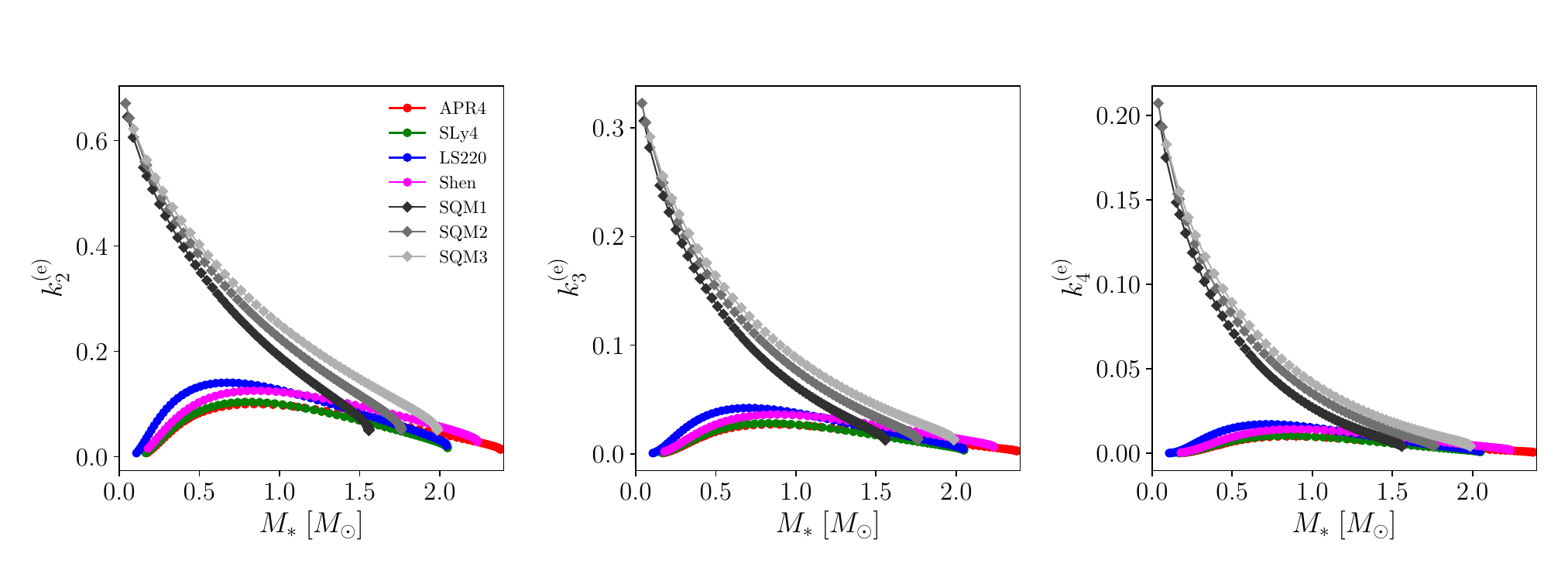}
  \caption{Electric-type tidal Love number $k_\ell^{\text{(e)}}$ for $\ell=2,3$, and $4$ as a function of the stellar mass $M_*$ [$M_\odot$] for all the equations of state.
  }
  \label{fig:k_e_3panel_vs_M}
\end{figure*}

\begin{figure*}[tbp]
  \centering
  \includegraphics[width=\linewidth]{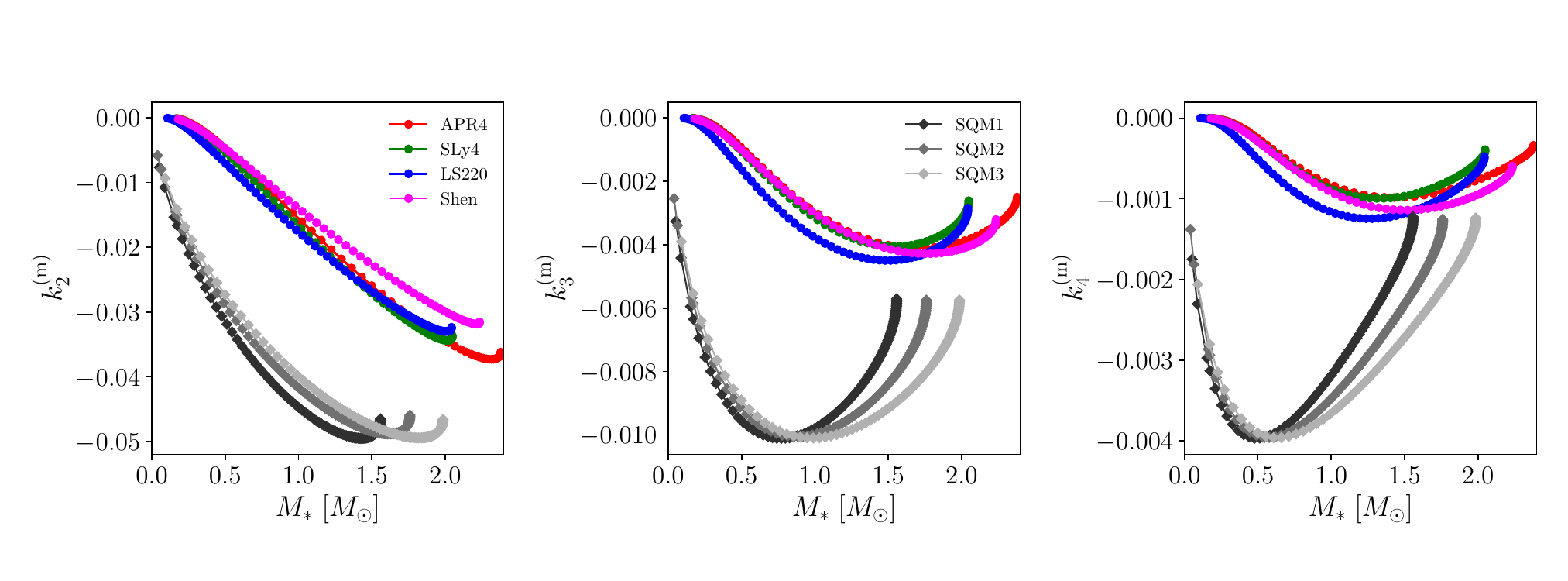}
  \caption{Same as \cref{fig:k_e_3panel_vs_M}, but for the magnetic-type tidal Love number $k_\ell^{\text{(m)}}$. Typical values of $k_2^{\text{(m)}}$ deviate significantly between hadronic and quark equations of state for astrophysically realistic masses as pointed out in Ref.~\cite{Fukushima2025-kp}. The situation is found to be similar for $k_3^{\text{(m)}}$ and $k_4^{\text{(m)}}$ except that the strong deviations occur at smaller masses for larger $\ell$.}
  \label{fig:k_mag_3panel_vs_M}
\end{figure*}

\subsection{Properties of tidal deformabilities and tidal Love numbers}
\label{sec:values_lambda_sigma}

\Cref{fig:M_vs_lambda_ell,fig:M_vs_sigma_ell} show the dimensionless electric- and magnetic-type tidal deformabilities, $\overline{\lambda}_{\ell} \coloneq \lambda_{\ell}/M_*^{2\ell+1}$ and $\overline{\sigma}_{\ell} \coloneq \sigma_{\ell}/M_*^{2\ell+1}$, respectively, for $\ell = 2,3$ and $4$ as functions of the stellar mass $M_*$ for all the equations of state studied here.
The overall trend is qualitatively similar for all the equations of state studied here and for $\ell=2$, $3$ and $4$.
These relations are, however, not universal. Different equations of state yield values of $\overline{\lambda}_{\ell}$ and $\overline{\sigma}_{\ell}$ that differ by orders of magnitude for a given value of $M_*$.

\Cref{fig:k_mag_3panel_vs_M,fig:k_e_3panel_vs_M} respectively plot the electric- and magnetic-type tidal Love numbers
\begin{align}
    k^{\text{(e)}}_\ell &= \frac{(2\ell-1)!!}{2} C^{2\ell+1} \overline{\lambda}_{\ell} , \\
k^{\text{(m)}}_\ell &= \frac{4(\ell+2) (2\ell-1)!! }{\ell-1} C^{2\ell+1} \overline{\sigma}_{\ell},
\end{align}
as functions of the stellar mass $M_*$ for all the seven equations of state.
As has been pointed out in Ref.~\cite{Fukushima2025-kp}, the magnetic-type quadrupolar tidal Love number $k_2^{\text{(m)}}$ takes distinct values for hadronic and quark equations of state, in line with the results for polytropic and incompressible models \cite{Damour2009-ic}. In particular, this distinction holds even for $M_* \gtrsim 1.3M_\odot$, where numerous observations have been made but neither the radius (\cref{fig:M-R_for_each_EoS}) nor $k_\ell^{\text{(e)}}$ makes a decisive difference. Instead, these quantities show significant deviations only for low-mass objects with $M_* \lesssim 1.0M_\odot$. This feature of $k_2^{\text{(m)}}$ could be useful for distinguishing between neutron stars and quark stars.

Our numerical results reveal that this distinction holds even for higher-order Love numbers $k_3^{\text{(m)}}$ and $k_4^{\text{(m)}}$. Furthermore, as $\ell$ becomes larger,
the mass range with the largest deviation shifts to lower masses.
Specifically, the mass $M_*$ at which $k^{\text{(m)}}_\ell$ takes its minimum decreases as the order $\ell$ increases for both classes of equations of state. As described above, the radius and $k_\ell^{\text{(e)}}$ also take distinct values for low-mass objects. The spread between neutron stars and quark stars also grows with $\ell$, both in the
minimum values of $k^{\text{(m)}}_\ell$ and in the masses at which they are attained. We note, however, that gravitational waveforms are directly affected  not by these Love numbers but by tidal deformabilities, $\overline{\lambda}_{\ell}$ and $\overline{\sigma}_{\ell}$. Because the latter do not show the striking distinction between neutron stars and quark stars, it is not straightforward to separate these two types of compact objects only from gravitational-wave observations.
Nevertheless, this property of $k_\ell^{\text{(m)}}$ motivates further theoretical and data-analysis study.

\begin{figure}[tbp]
  \centering
  \includegraphics[width=0.8\linewidth]{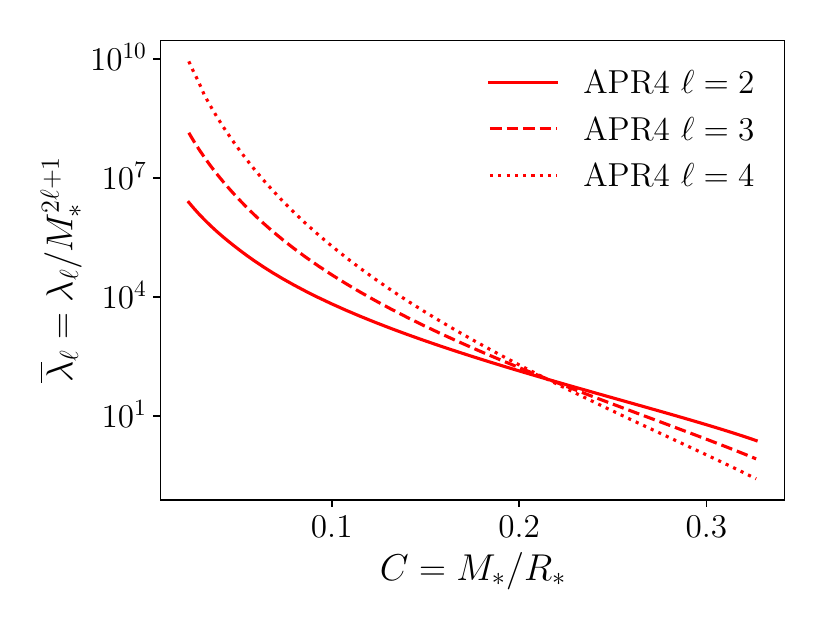}
  \caption{$\overline{\lambda}_\ell$ for $\ell=2,3$, and $4$ as a function of compactness $C=M_*/R_*$ for the APR4 equation of state. Solid, dashed, and dotted curves correspond to $\ell=2,3$ and $4$, respectively.%
  }
  \label{fig:lambda_ell_vs_C}
\end{figure}

\begin{figure}[tbp]
  \centering
  \includegraphics[width=0.8\linewidth]{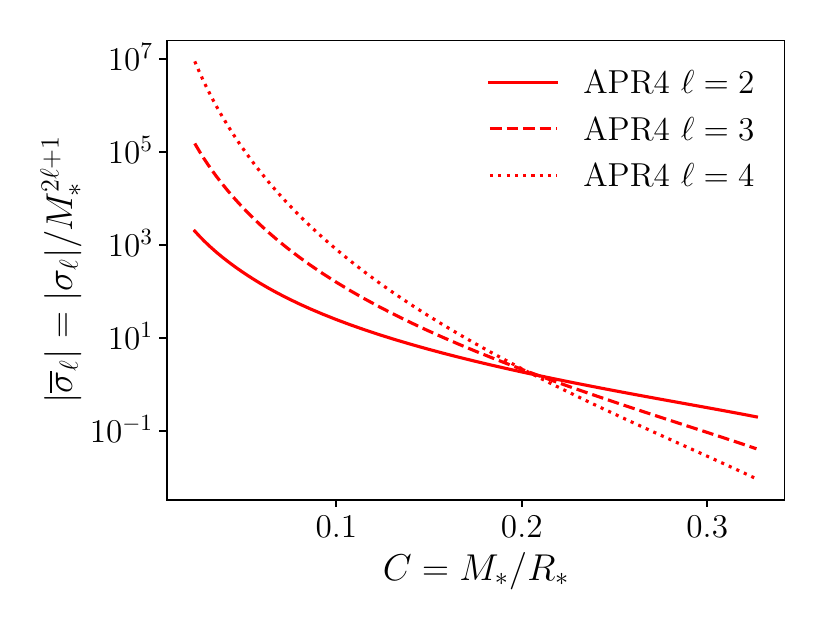}
  \caption{Same as \cref{fig:lambda_ell_vs_C}, but for $|\overline{\sigma}_\ell|$.}
  \label{fig:sigma_ell_vs_C}
\end{figure}

To compare tidal deformabilities at different orders, \cref{fig:lambda_ell_vs_C,fig:sigma_ell_vs_C} show $\overline{\lambda}_{\ell}$ and $\overline{\sigma}_{\ell}$ as functions of the compactness $C$ for the APR4 equation of state. The compactness dependence of tidal deformabilities steepens with increasing $\ell$, because $\overline{\lambda}_\ell = \lambda_\ell/M_*^{2\ell+1} \propto k^{\text{(e)}}_\ell\, C^{-(2\ell+1)}$ and $\overline{\sigma}_\ell \propto k^{\text{(m)}}_\ell\, C^{-(2\ell+1)}$.
The deviation from $C^{-(2\ell + 1)}$ originates from the $C$ dependence of the Love numbers. Since the variation in $R_*$ is much smaller than that in $M_*$ in the region we are interested in (see \cref{fig:M-R_for_each_EoS}), the compactness $C$ is nearly proportional to the stellar mass $M_*$.

We also find that the $\overline{\lambda}_{\ell}=\overline{\lambda}_{\ell}(C)$ curves for all $\ell=2, 3$, and $4$ intersect at almost the same point, $C \sim 0.20$ for the APR4 equation of state.
 The specific value of $C$ for this intersection depends on the equation of state. For example, the corresponding value
is $C \sim 0.23$ for SQM2.
The same holds for the $\overline{\sigma}_{\ell}=\overline{\sigma}_{\ell}(C)$ curves, which intersect at compactness values comparable to those of the $\overline{\lambda}_{\ell}=\overline{\lambda}_{\ell}(C)$ curves.
On closer inspection, however, the curves do not cross at exactly the same point, so this intersection appears coincidental.

\begin{figure*}[tbp]
\centering
\includegraphics[width=0.97\linewidth]{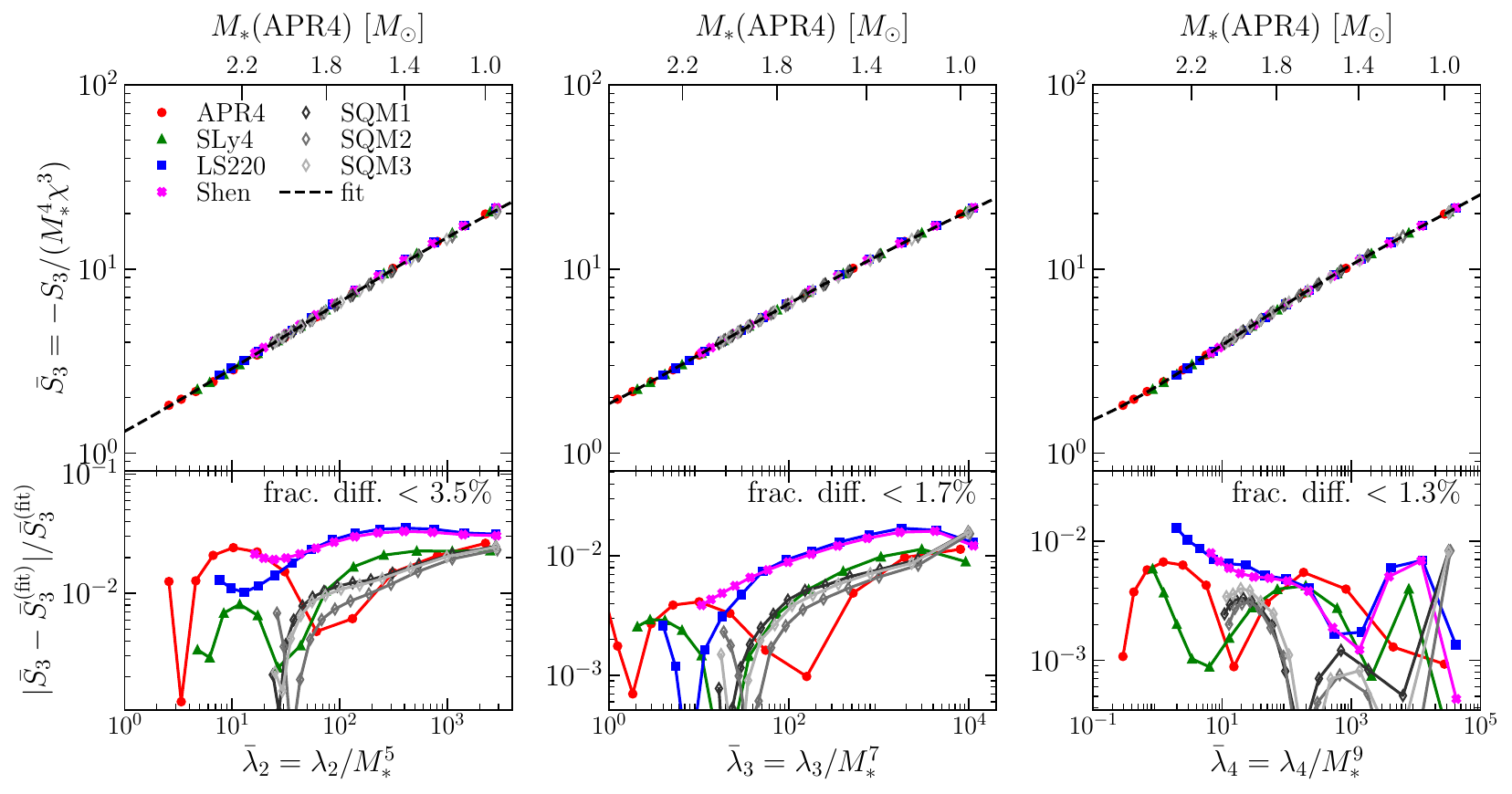}
\caption{(Top) $\overline{S}_3=\overline{S}_3(\overline{\lambda}_{\ell_\lambda})$ relations for all the seven equations of state. Hadronic and quark equations of state are presented with filled symbols and open diamonds, respectively. For a given equation of state, each point is parametrized by the compactness $C=M_*/R_*$ or, equivalently, by the stellar mass $M_*$. For reference, the top axes show the corresponding stellar mass $M_*$ of APR4. The black dashed line is the fit constructed by \cref{eq:fitting_function}. (Bottom) Fractional difference of each data point from the fitting formula. Each relation is nearly equation-of-state-insensitive with a fractional error of $\mathcal{O}(1\%)$, with the error decreasing for larger $\ell_\lambda$.}
\label{fig:S3_lam_relation}
\end{figure*}

\begin{figure*}[t]
\centering
\includegraphics[width=\linewidth]{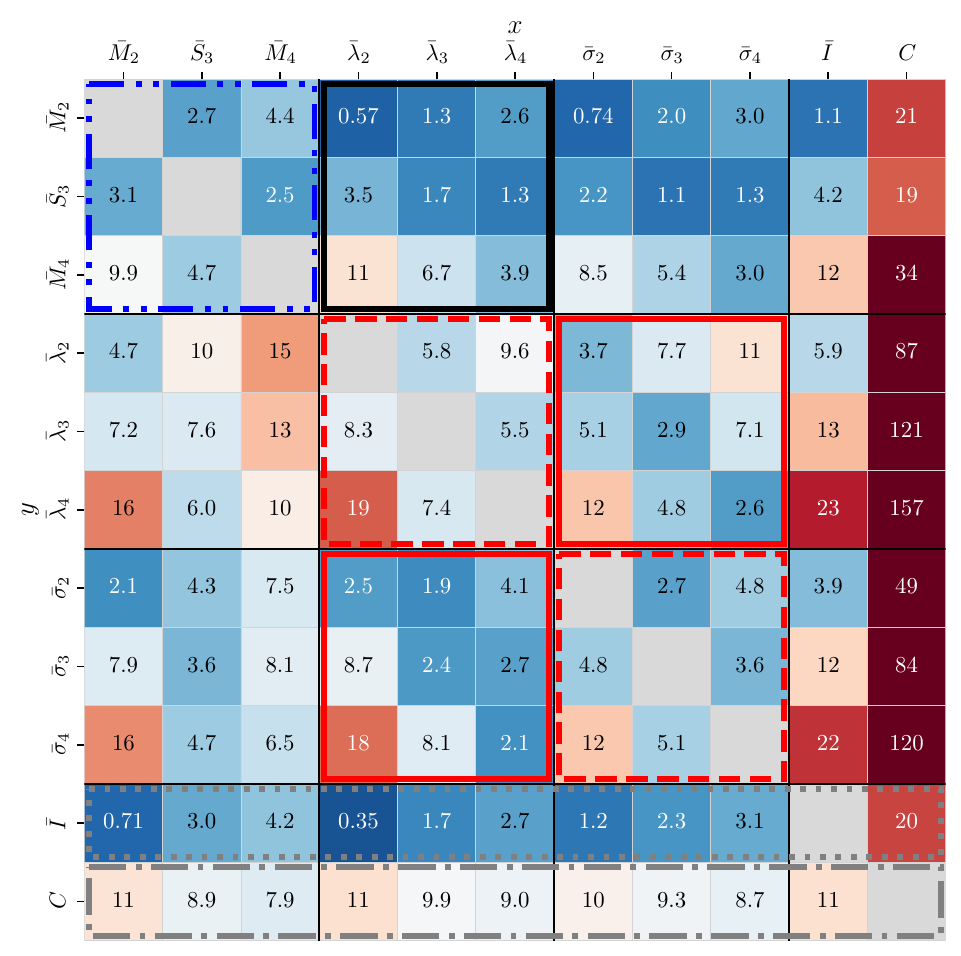}
\caption{Maximum fractional difference expressed as \% of universal relations $y = y(x)$ with $y$ in rows and $x$ in columns.
All the seven equations of state (APR4, SLy4, LS220, Shen, SQM1, SQM2, SQM3) are used for fitting.
Color coding shows the accuracy of the relation (darker blue indicates a smaller maximum fractional difference and darker red the opposite).
The various line styles enclosing specific regions indicate the groups of relations discussed in the text:\\[2pt]
\textbf{Solid black line}: $\overline{M}_{\ell_M}=\overline{M}_{\ell_M}(\overline{\lambda}_{\ell_\lambda})$ and $\overline{S}_{\ell_S}=\overline{S}_{\ell_S}(\overline{\lambda}_{\ell_\lambda})$ relations.\\
\textbf{Blue dot-dot-dashed line}: relations among the spin multipoles $\overline{M}_2$, $\overline{S}_3$ and $\overline{M}_4$.\\
\textbf{Solid red line}: $\overline{\lambda}_{\ell_\lambda}=\overline{\lambda}_{\ell_\lambda}(\overline{\sigma}_{\ell_\sigma})$ and $\overline{\sigma}_{\ell_\sigma}=\overline{\sigma}_{\ell_\sigma}(\overline{\lambda}_{\ell_\lambda})$ relations.\\
\textbf{Dashed red line}: $\overline{\lambda}_{\ell_\lambda}=\overline{\lambda}_{\ell_\lambda}(\overline{\lambda}_{\ell'_\lambda})$ and $\overline{\sigma}_{\ell_\sigma}=\overline{\sigma}_{\ell_\sigma}(\overline{\sigma}_{\ell'_\sigma})$ relations.\\
\textbf{Gray dotted line}: $\overline{I}=\overline{I}(X)$ relations.\\
\textbf{Gray  dot-dashed line}: $C=C(X)$ relations, with $X$ being an arbitrary parameter.\\
See \cref{sec:UR_various_params} for more details.
}
\label{tab:universal_relation_errors_color_without_poly}
\end{figure*}

\begin{figure*}[tbp]
\centering
\includegraphics[width=0.8\linewidth]{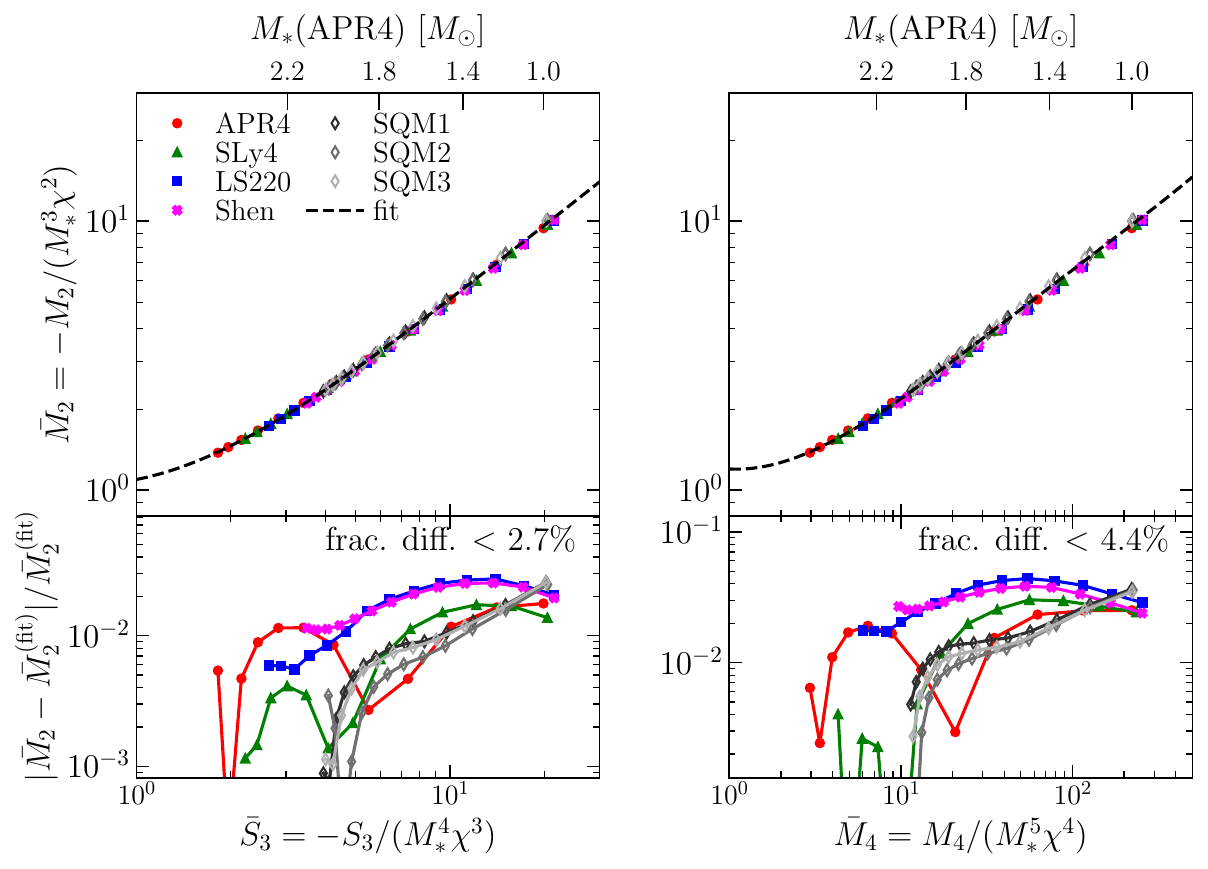}
\caption{Same as \cref{fig:S3_lam_relation}, but for the $\overline{M}_2=\overline{M}_2(\overline{S}_3)$ and $\overline{M}_2=\overline{M}_2(\overline{M}_4)$ relations.}
\label{fig:M2_S3M4_relation}
\end{figure*}

\subsection{Systematic assessment of universal relations among various parameters}
\label{sec:UR_various_params}
We next systematically study 110 relations among 11 parameters, $X \coloneqq (\overline{M}_2, \overline{S}_3, \overline{M}_4, \overline{\lambda}_2, \overline{\lambda}_3, \overline{\lambda}_4, \overline{\sigma}_2, \overline{\sigma}_3, \overline{\sigma}_4, \overline{I}, C)$, focusing on their degree of universality. We note that we treat the relation $x(y)$ as distinct from $y(x)$ because they give rise to different equation-of-state variations. To the best of our knowledge, the following 22 of these 110 relations have been studied previously~\cite{Yagi2016-pv}:
\begin{itemize}
    \item $I$-$C$ relations: $\overline{I}(C)$~\cite{Ravenhall1994-jm,Lattimer2001-tj,Bejger2002-cq,Lattimer2005-dp,Breu2016-xq,Staykov2016,Yagi2016-pv,Baubock2013-jk} (Refs.~\cite{Ravenhall1994-jm,Lattimer2001-tj,Bejger2002-cq,Lattimer2005-dp} expressed the relation in terms of $I/(M_*R_*^2)$ instead of $\overline{I}$);
    \item $Q$-$C$ relations: $\overline{M}_2(C)$ \cite{Urbanec2013-ps,Yagi2013-pz};
    \item  Love-$C$ relations: $\overline{\lambda}_2(C)$ \cite{Yagi2013-pz,Yagi2013-af}, $\overline{\lambda}_3(C)$ \cite{Yagi2013-af}, $\overline{\sigma}_2(C)$~\cite{Sotani2025-cj,Yagi2013-af}, $C(\overline{\lambda}_2)$~\cite{Maselli2013-wz,Godzieba2020-sh,Pradhan2023-sa}, and $C(\overline{\lambda}_3)$, $C(\overline{\lambda}_4)$~\cite{Godzieba2020-sh};
    \item $I$-Love-$Q$ relations: $\overline{M}_2(\overline{\lambda}_2)$, $\overline{I}(\overline{\lambda}_2)$, $\overline{I}(\overline{M}_2)$~\cite{Yagi2013-pz,Yagi2013-science},
    $\overline{\lambda}_2(\overline{I})$, $\overline{\lambda}_3(\overline{I})$, $\overline{\lambda}_4(\overline{I})$~\cite{Pani2015-bq};
    \item Three-hair relations: $\overline{S}_3(\overline{M}_2)$~\cite{Yagi2014-yb,Pappas2013-wh} and $\overline{M}_4(\overline{M}_2)$~\cite{Yagi2014-yb};
    \item Multipole Love relations: $\overline{\lambda}_3(\overline{\lambda}_2)$, $\overline{\lambda}_4(\overline{\lambda}_2)$, and $\overline{\sigma}_2(\overline{\lambda}_2)$~\cite{Yagi2013-af}, $\overline{\sigma}_3(\overline{\lambda}_2)$~\cite{Pradhan2023-sa},
    $\overline{\sigma}_3(\overline{\lambda}_3)$,
    $\overline{\sigma}_4(\overline{\lambda}_4)$~\cite{Pani2015-bq}.
\end{itemize}
As in \cref{sec:values_lambda_sigma}, we use positive dimensionless spin multipoles and moment of inertia: $\overline{M}_\ell \coloneq (-1)^{\ell/2} M_\ell/(M_*^{\ell+1} \chi^{\ell})$, $\overline{S}_\ell \coloneq (-1)^{(\ell-1)/2} S_\ell/(M_*^{\ell+1} \chi^{\ell})$, and $\overline{I} \coloneq I/M_*^3$.
Because we focus only on the leading-in-spin term, the spin parameter $\chi \coloneqq S_1/M_*^2$ is identical to $J_* / M_*^2$.
For magnetic-type tidal deformabilities, we always use $|\overline{\sigma}_\ell|$ in the relations below.
Hereafter, the orders of the electric- and magnetic-type  spin multipoles and the electric- and magnetic-type tidal deformabilities are denoted by $\ell_M$, $\ell_S$, $\ell_\lambda$, and $\ell_\sigma$, respectively, so that the two orders entering a relation are kept distinct. \Cref{fig:S3_lam_relation} shows $\overline{S}_3=\overline{S}_3(\overline{\lambda}_{\ell_\lambda})$ relations as representative examples of universal relations.

We construct fitting formulas of the form
\begin{equation}
\label{eq:fitting_function}
\ln y = a + b \ln x + c (\ln x)^2 + d (\ln x)^3 + e (\ln x)^4,
\end{equation}
for all the ordered pairs in $X$ using data with $\overline{\lambda}_2 < 3000$. This bound is
much weaker than the GW170817 bound~\cite{The-LIGO-Scientific-Collaboration2018-rw}, which applies to stars with masses of $1.35$--$1.4\,M_\odot$. Hence, our analysis covers a broader mass range (see~\cref{fig:M-R_for_each_EoS}). When we assess the universality of these relations, we distinguish the fractional difference, i.e., the deviation from the fit at a given mass and equation of state, from the \emph{maximum} fractional difference, i.e., its largest value across all the masses and equations of state. Three different types of fits are constructed for each pair by using (i) hadronic equations of state (APR4, SLy4, LS220, Shen) only, denoted by NS, (ii) quark equations of state (SQM1, SQM2, SQM3) only, denoted by QS, and (iii) all the seven equations of state, denoted by NS \& QS. The fitting coefficients for the relations discussed in this section are listed in \cref{table:maintext_fitting_coeffs} for each of the three fits, and those for all the 110 ordered pairs are provided in machine-readable form in the data repository (see Data Availability).
If the type of a compact object can be identified through means other than gravitational waves, one may adopt the NS or QS fits, which have smaller maximum fractional differences than those in the type-agnostic NS \& QS fits. For example, if multimessenger observations of a binary-neutron-star merger are successfully conducted, the absence of a
kilonova, expected when quark matter is
strongly bound, could serve as a means for identification~\cite{Miao2025-qs}. Unless such an identification is available,
the combined NS \& QS fit should be adopted.

\input{tables/fit_coefficients_combined_maintext.tex}

\Cref{tab:universal_relation_errors_color_without_poly} shows the maximum fractional differences of the universal relations among 11 parameters, obtained by fitting all the seven equations of state.
Parameters on the vertical (horizontal) axis correspond to $y$ ($x$) in \cref{eq:fitting_function}.
The color coding shows the accuracy of the relation. Specifically, darker blue (red) indicates a smaller (larger) maximum fractional difference. Results obtained by restricting the fits to the four hadronic or three quark equations of state are presented in \cref{section:Other_UR_among_various_params}.
The overall trends are consistent with those of previous studies when available~\cite{Yagi2013-af,Yagi2013-pz,Yagi2014-yb}, but the values themselves are not directly comparable.
For example, we obtain a $3.1\%$ error for the $\overline{S}_3(\overline{M}_2)$ relation, while Ref.~\cite{Yagi2014-yb} reports a larger error of $\mathcal{O}(10\%)$.
This mainly reflects the fact that we limit the number of equations of state and the range of compactness.
A meaningful comparison is therefore the one within our own setup.

Some of the relations involving higher-order spin multipoles or tidal deformabilities have maximum fractional differences as small as $1\%$--$2\%$. For example, as presented in \cref{fig:S3_lam_relation}, the $\overline{S}_3 (\overline{\lambda}_3)$ and $\overline{S}_3 (\overline{\lambda}_4)$ relations hold within $1.7\%$ and $1.3\%$ errors, respectively, which are smaller than those in the $\overline{S}_3(\overline{M}_2)$ relation studied previously by factors of $1.8$ and $2.4$, respectively. Therefore, these relations may be useful for gravitational-wave parameter estimation.
Indeed, $\overline{S}_3$ has a non-negligible effect on the gravitational-wave phase for rapidly rotating stars ($\chi \gtrsim 0.1$)~\cite{Haberland2025-ll,Kuan2025-yq}, and these small maximum fractional differences
allow this contribution to be incorporated into the waveform template through these relations.

As found in Ref.~\cite{Chan2014-bp} for the $f$-Love relation, the ``diagonal'' relations, i.e., the relations between two quantities of the same order $\ell$, give smaller maximum fractional differences
for the $\overline{M}_2(\overline{\lambda}_{\ell_\lambda})$ and $\overline{M}_4(\overline{\lambda}_{\ell_\lambda})$ relations than the ``off-diagonal'' cases. They are enclosed by the solid black line in \cref{tab:universal_relation_errors_color_without_poly}, and the $\overline{M}_2(\overline{\lambda}_{\ell_\lambda})$ relations are presented in \cref{fig:M2_lam_relation} in \cref{sec:bh_limit_explanation}.
The maximum fractional differences of these relations are smaller when $\ell_\lambda$ is closer to $\ell_M$, and vice versa.
The same holds for the $\overline{M}_{\ell_M}(\overline{\sigma}_{\ell_\sigma})$ relations.
This behavior is also consistent with the analytic results for the Newtonian limit of the generalized Tolman model presented later in \cref{sec:results_and_discussions_II}.
By contrast, the above diagonal trend does not hold for the $\overline{S}_3(\overline{\lambda}_{\ell_\lambda})$ relations (see again \cref{fig:S3_lam_relation}). The relation $\overline{S}_3(\overline{\lambda}_4)$ has a smaller maximum fractional difference than $\overline{S}_3(\overline{\lambda}_3)$, so here the universality instead improves as $\ell_\lambda$ increases. This is also consistent with the analytic results presented later in \cref{sec:results_and_discussions_II}.
These deviations from the diagonal trend are only seen in a limited number of relations:
$\overline{S}_3(\overline{\lambda}_{\ell_\lambda})$,
$\overline{\sigma}_2(\overline{\lambda}_{\ell_\lambda})$, $\overline{\lambda}_3(\overline{\mathcal M}_\ell)$,
$\overline{\lambda}_4(\overline{\mathcal M}_\ell)$ and
$\overline{\sigma}_4(\overline{\mathcal M}_\ell)$,
where $\overline{\mathcal M}_\ell$ collectively denotes $\overline{M}_2$, $\overline{S}_3$ or $\overline{M}_4$.
These departures from the diagonal trend are nevertheless mild. In every case,
 the off-diagonal minimum and the diagonal value differ by at most a factor of $1.7$.
Hence, the diagonal relations may be regarded as a rule of thumb for the universal choice, in line with the suggestion of Ref.~\cite{Chan2014-bp}.

Our results for the $\overline{M}_{\ell_M}(\overline{S}_3)$ and $\overline{S}_3(\overline{M}_{\ell_M})$ relations (the blue dot-dot-dashed line in \cref{tab:universal_relation_errors_color_without_poly}) extend those of Ref.~\cite{Yagi2014-yb}, which investigated the $\overline{M}_4(\overline{M}_2)$ and $\overline{S}_3(\overline{M}_2)$ relations. We find that the inverse relations $\overline{M}_2(\overline{M}_4)$ and $\overline{M}_2(\overline{S}_3)$, shown in \cref{fig:M2_S3M4_relation}, yield smaller maximum fractional differences. As discussed in \cref{Partial_Explanation_by_order_of_C}, this is explained by the dependence of each parameter on $C$.

The following three trends are observed for the maximum fractional differences of the relations between tidal deformabilities, i.e., $\overline{\lambda}_{\ell_\lambda}(\overline{\sigma}_{\ell_\sigma})$, $\overline{\sigma}_{\ell_\sigma}(\overline{\lambda}_{\ell_\lambda})$ (enclosed by the solid red line in \cref{tab:universal_relation_errors_color_without_poly}), $\overline{\lambda}_{\ell_\lambda}(\overline{\lambda}_{\ell'_\lambda})$, and $\overline{\sigma}_{\ell_\sigma}(\overline{\sigma}_{\ell'_\sigma})$ (the dashed red line) relations, where a prime is used to distinguish deformabilities of the same class at different orders.
\begin{enumerate}
    \item
The maximum fractional differences of $\overline{\lambda}_{\ell_\lambda}(\overline{\sigma}_{\ell_\sigma})$ and $\overline{\sigma}_{\ell_\sigma}(\overline{\lambda}_{\ell_\lambda})$ relations tend to become smaller in diagonal relations and larger in relations with more distinct orders, as in the $\overline{M}_{\ell_M} (\overline{\lambda}_{\ell_\lambda})$ and $\overline{M}_{\ell_M}(\overline{\sigma}_{\ell_\sigma})$ cases.
\item The maximum fractional differences of the relations between $\overline{\lambda}_{\ell_\lambda}$ and $\overline{\sigma}_{\ell_\sigma}$ with $\ell_\lambda=\ell_\sigma$ are smaller when $\overline{\sigma}_{\ell_\sigma}$ is taken to be the dependent variable (e.g., $\overline{\sigma}_2(\overline{\lambda}_2)$ rather than $\overline{\lambda}_2(\overline{\sigma}_2)$). When the orders of the two parameters are different, expressing the lower-$\ell$ parameter as a function of the higher-$\ell$ one (e.g., $\overline{\lambda}_2(\overline{\lambda}_3)$ rather than $\overline{\lambda}_3(\overline{\lambda}_2)$) yields a smaller maximum fractional difference.
This may be explained by the dependence on $C$, as discussed in \cref{Partial_Explanation_by_order_of_C}.
\item The $\overline{\sigma}_{\ell_\sigma}(\overline{\sigma}_{\ell'_\sigma})$ relations
have maximum fractional differences $\sim 1.4$--$2.2$ times smaller than the corresponding $\overline{\lambda}_{\ell_\lambda}(\overline{\lambda}_{\ell'_\lambda})$ relations.
This may be related to the fact that the magnetic-type (odd-parity) metric perturbations do not induce matter perturbations~\cite{Thorne1967-pv}.
In fact, for most choices of $X$, the relations $X(\overline{\sigma}_{\ell_\sigma})$ and $\overline{\sigma}_{\ell_\sigma}(X)$
give smaller maximum fractional differences than $X(\overline{\lambda}_{\ell_\lambda})$ and $\overline{\lambda}_{\ell_\lambda}(X)$, with a notable exception being $\overline{M}_2(\overline{\lambda}_{\ell_\lambda})$.

\end{enumerate}

\begin{figure}[tbp]
\centering
\includegraphics[width=0.97\linewidth]{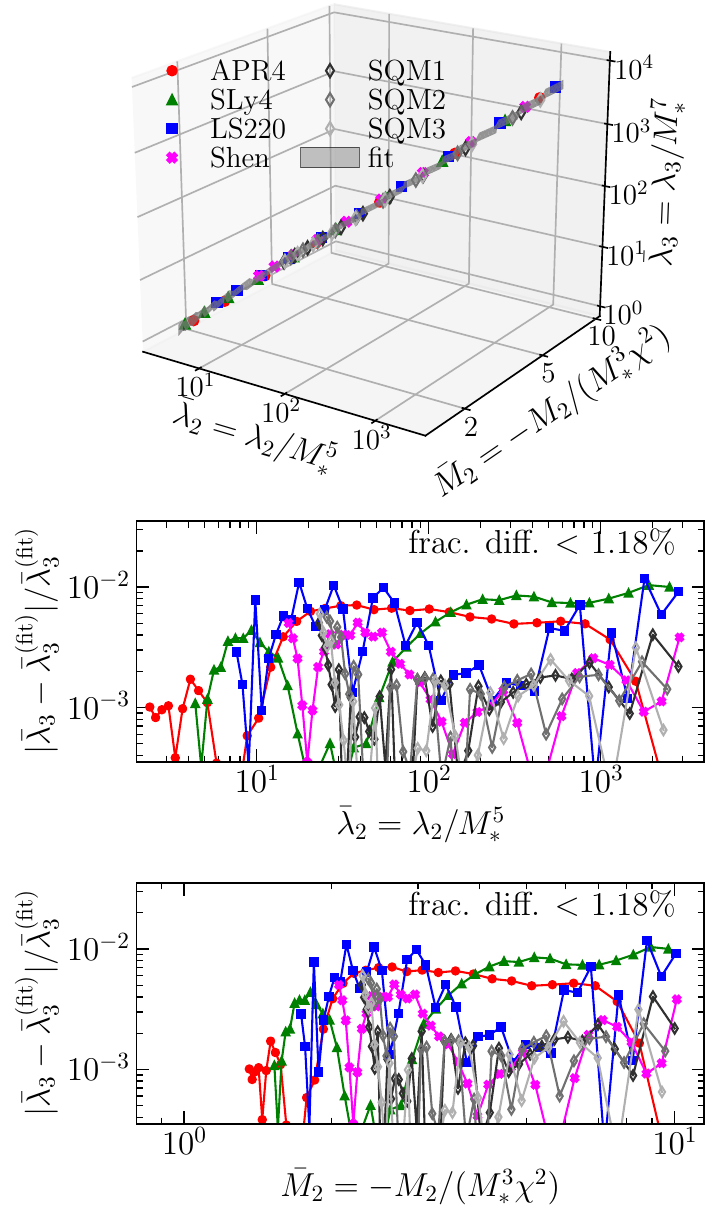}
\caption{(Top) Two-parameter $\overline{\lambda}_3(\overline{\lambda}_2,\overline{M}_2)$ relation for all the equations of state. The (barely visible) gray surface is the fit. (Middle) Fractional difference of each data point from the fit in Eq.~\eqref{eq:fitting_function_twoparam} plotted against $\overline{\lambda}_2$. The maximum fractional difference is $1.18\%$, smaller than that of any single-parameter fit for $\overline{\lambda}_3$. (Bottom) Same as the middle panel, but plotted against $\overline{M}_2$.
}
\label{fig:lam3_lam2M2_relation}
\end{figure}

\begin{table*}[tbp]
    \centering
    \caption{Coefficients $a_{pq}$ for the two-parameter relation $\overline{\lambda}_3 (\overline \lambda_2, \overline{M}_2)$, \cref{eq:fitting_function_twoparam}. The range is restricted to $p+q \le 4$.
    We show 8 digits of coefficients to avoid accidental cancellation of terms in the fit.}
    \begin{tabular}{cc|ccccc}
         \hline \hline
       &  &&&$q$&&\\
        &  & $0$ & $1$ & $2$ & $3$ & $4$ \\
         \hline
        & $0$ & $6.5950625$ & $-36.279632$ & $103.48888$ & $510.24489$ & $-1553.3810$ \\
       &  $1$ & $13.615742$ & $-85.718308$ & $-337.91718$ & $1653.6199$ & --- \\
      $p$ &  $2$ & $16.449884$ & $64.034023$ & $-647.45434$ & --- & --- \\
       &  $3$ & $-2.5793688$ & $109.93286$ & --- & --- & --- \\
       &  $4$ & $-6.7763979$ & --- & --- & --- & --- \\
         \hline \hline
    \end{tabular}
        \label{tab:twoparam}
\end{table*}

We find that it is sometimes useful to express a quantity as a function of two independent parameters to achieve small maximum fractional differences. For example, most of the $\overline{\lambda}_{\ell_\lambda}(X)$ relations with $\ell_\lambda =3$ or $4$
do not have maximum fractional differences as small as those of $\overline{S}_3(\overline{\lambda}_{\ell_\lambda})$ discussed above. Although $\overline{\lambda}_{\ell_\lambda}(\overline{\sigma}_{\ell_\sigma})$ and $\overline{\lambda}_3(\overline{\lambda}_4)$ are relatively universal, these relations require independent parameters which may not be optimal for gravitational-wave parameter estimation.
Here, the maximum fractional difference for $\overline{\lambda}_3$ is improved by a multiparameter fit,
\begin{equation}
\label{eq:fitting_function_twoparam}
\ln \overline{\lambda}_3 = \sum_{\substack{p,q \geq 0 \\ p+q \leq 4}} a_{pq}\,
\left(\ln \frac{\overline{\lambda}_2}{100}\right)^p
\left(\ln \frac{\overline{M}_2}{3}\right)^q,
\end{equation}
with the coefficients presented in \cref{tab:twoparam}.
We divide $\overline{\lambda}_2$ by 100 and $\overline{M}_2$ by 3 and show 8 digits of coefficients to avoid cancellation.  This $\overline{\lambda}_3(\overline{\lambda}_2,\overline{M}_2)$ relation is shown in~\cref{fig:lam3_lam2M2_relation}, for which the maximum fractional difference is $1.18\%$.
We plan to explore in a follow-up study the extent to which the small fractional differences in two-parameter universal relations can enhance gravitational-wave parameter estimation.

The maximum fractional differences of the $\overline{I}(X)$ relations (enclosed by the gray dotted line in \cref{tab:universal_relation_errors_color_without_poly}) become larger as the order $\ell$ of the independent variable becomes larger. The same holds for $X (\overline{I})$. Since $I$ scales as the second moment of the mass distribution and pairs naturally with $\ell=2$ quantities, this result is consistent with the behavior that the diagonal relations are more universal.

Lastly, among the $C(X)$ relations (the gray dot-dashed line), which are adopted in the radius measurement of GW170817~\cite{The-LIGO-Scientific-Collaboration2018-rw}, those involving higher-order spin multipoles and tidal deformabilities show weaker equation-of-state dependence than those involving lower-order ones. By contrast, the inverse relations, $X(C)$, tend to degrade as $\ell$ increases. Although this may appear counterintuitive, the qualitative trend is explained by the compactness dependence of $X$ discussed in \cref{Partial_Explanation_by_order_of_C}. In any ordered pair, the maximum fractional differences are not reduced to $\mathcal{O}(1\%)$.

\subsection{Role of the compactness dependence in universality}
\label{Partial_Explanation_by_order_of_C}

\begin{figure*}[tbp]
\centering
\includegraphics[width=0.8\linewidth]{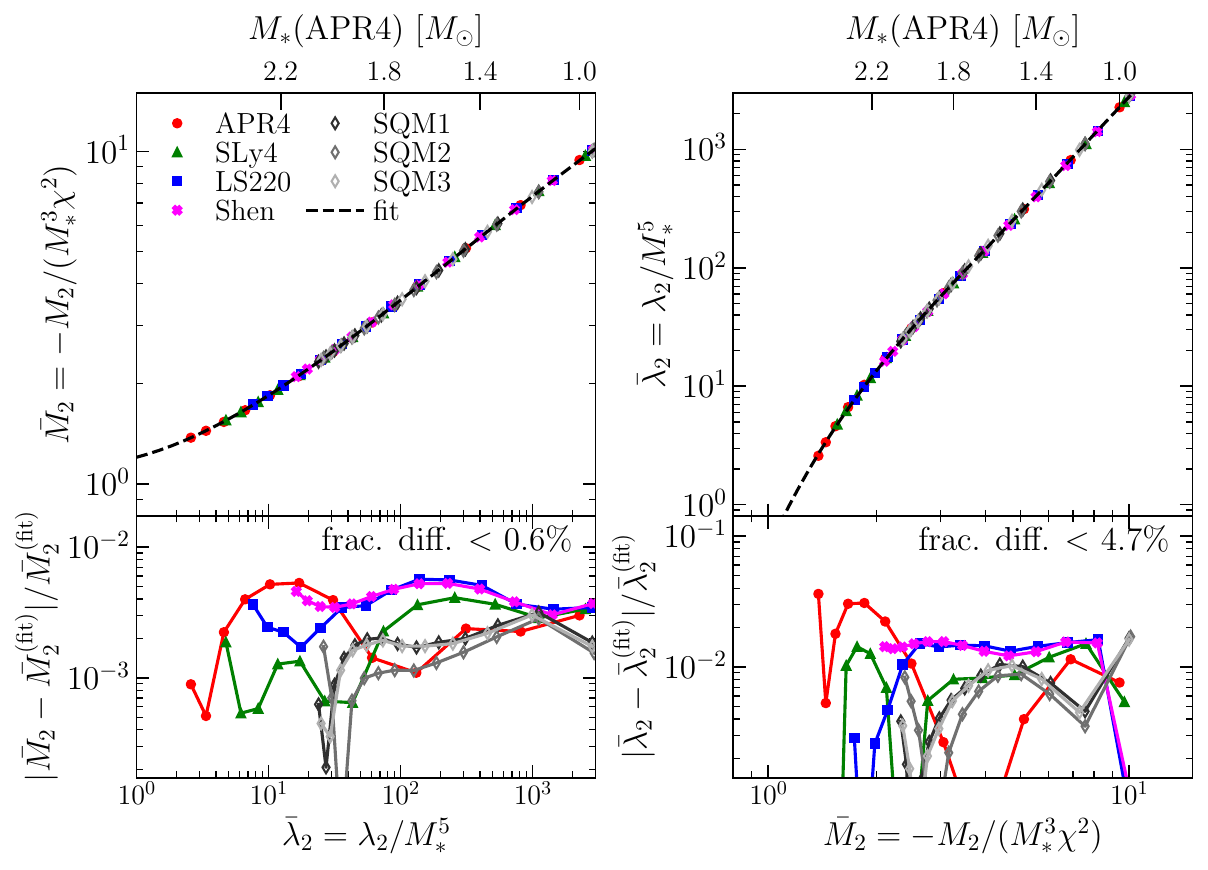}
\caption{Same as \cref{fig:S3_lam_relation}, but for the $\overline{M}_2(\overline{\lambda}_2)$ (left) and $\overline{\lambda}_2(\overline{M}_2)$ (right) relations. Their maximum fractional differences differ by a factor of 8.
}
\label{fig:M2lam2_lam2M2_relation}
\end{figure*}

The fractional differences in the universal relations vary depending on which quantity is expressed in terms of the other. For example, the maximum fractional difference is 0.57\% for the celebrated Love-$Q$ relation, $\overline{M}_2 (\overline{\lambda}_2)$, while the value degrades by about an order of magnitude for its inverse, $\overline{\lambda}_2 (\overline{M}_2)$.
\Cref{fig:M2lam2_lam2M2_relation} compares these relations. The fractional differences plotted in the bottom panels for the paired relations with interchanged axes differ mostly in the overall scaling, and the trend is approximately unchanged.

This difference between the fractional differences can be understood through the power-law dependence of each quantity on the compactness $C=M_*/R_*$, as follows.
Since $\overline{M}_{\ell_M} \sim C^{-\ell_M/2}$, $\overline{S}_{\ell_S} \sim C^{-(\ell_S-1)/2}$,  $\overline{\lambda}_{\ell_\lambda} \sim C^{-(2\ell_\lambda+1)}$, and $\overline{\sigma}_{\ell_\sigma} \sim C^{-(2\ell_\sigma+1)}$ are expected to hold from the scaling in the Newtonian limit~\cite{Laarakkers1997-mh,Yagi2013-pz},
the relations among these quantities are approximately obtained by eliminating $C$ from their expressions.
Assuming that the equation-of-state dependence of these relations is small,
the relation between $\overline{M}_2$ and $\overline{\lambda}_2$, say, can be expressed as
\begin{equation}
    \label{eq:M2lam2_universality}
  (\overline{M}_2)^{-1} (\overline{\lambda}_2)^{1/5} \sim D_{M_2 \lambda_2}\bigl[1+d_{M_2 \lambda_2} \delta_{\mathrm{EoS}}\bigr],
\end{equation}
where $D$ and $d$ are equation-of-state-independent coefficients
and $\delta_{\mathrm{EoS}}$ schematically parametrizes the equation-of-state variation. We will show in \cref{sec:analytic_understanding} that the relations for the generalized Tolman model in the Newtonian limit take this form when expanded about the incompressible limit.
Then, the $\overline{M}_2(\overline{\lambda}_2)$ and $\overline{\lambda}_2 (\overline{M}_2)$ relations are expressed respectively as
\begin{align}
  \overline{M}_2 & \sim (\overline{\lambda}_2)^{1/5}\, D_{M_2 \lambda_2}^{-1} \bigl[1 - d_{M_2 \lambda_2}\delta_{\mathrm{EoS}}\bigr],
  \label{eq:M2_from_lam2} \\
  \overline{\lambda}_2 & \sim (\overline{M}_2)^{5}\, D_{M_2 \lambda_2}^{5} \bigl[1 + 5d_{M_2 \lambda_2}\delta_{\mathrm{EoS}}\bigr].
  \label{eq:lam2_from_M2}
\end{align}
The factor of 5 difference between the coefficients of $\delta_\text{EoS}$ may approximately explain the difference by a factor of $\sim 8$ in the maximum fractional difference of the $\overline{M}_2(\overline{\lambda}_2)$ and $\overline{\lambda}_2(\overline{M}_2)$ relations.
In general, expressing a quantity with a smaller absolute power of $C$ in terms of one with a larger absolute power of $C$ tends to give a smaller fractional difference.
That is, if $x \propto C^a, y\propto C^b$ and $|a|>|b|$, then $y(x)$ is expected to give a smaller fractional difference than $x(y)$. This is qualitatively consistent with the results presented in \cref{tab:universal_relation_errors_color_without_poly}.

Even if the relation $y(x)$ does not have a small equation-of-state variation, the two relations $z(y)$ and $z(x)=z(y(x))$ can have small fractional differences.
For example, the $\overline{\lambda}_3(\overline{\lambda}_2)$
relation has a maximum fractional difference of $8.3\%$,
while those of the $\overline{M}_2(\overline{\lambda}_2)$ and $\overline{M}_2(\overline{\lambda}_3)$ relations are as small as $0.57\%$ and $1.3\%$, respectively.
This suppression can also be explained by the power-law dependence on $C$.
In a similar manner to \cref{eq:M2lam2_universality}, we may also write
\begin{align}
  (\overline{M}_2)^{-1} (\overline{\lambda}_3)^{1/7} &\sim D_{M_2 \lambda_3}\bigl[1+d_{M_2 \lambda_3} \delta_{\mathrm{EoS}}\bigr], \label{eq:M2lam3_universality}\\
  (\overline{\lambda}_2)^{1/5} (\overline{\lambda}_3)^{-1/7} &\sim D_{\lambda_2 \lambda_3}\bigl[1+d_{\lambda_2 \lambda_3} \delta_{\mathrm{EoS}}\bigr], \label{eq:lam2lam3_universality}
\end{align}
which are rewritten as
\begin{align}
\overline{M}_2 \sim (\overline{\lambda}_3)^{1/7}\, D_{M_2 \lambda_3}^{-1} \bigl[1 - d_{M_2 \lambda_3}\delta_{\mathrm{EoS}}\bigr], \label{eq:M2_from_lam3}\\
\overline{\lambda}_3 \sim (\overline{\lambda}_2)^{7/5}\, D_{\lambda_2 \lambda_3}^{-7} \bigl[1 - 7d_{\lambda_2 \lambda_3}\delta_{\mathrm{EoS}}\bigr]. \label{eq:lam3_from_lam2}
\end{align}
Substituting \cref{eq:lam3_from_lam2} into \cref{eq:M2_from_lam3}, we find
\begin{equation}
  \overline{M}_2
 \sim (\overline{\lambda}_2)^{1/5} D_{\lambda_2 \lambda_3}^{-1} D_{M_2 \lambda_3}^{-1} \bigl[1 - (d_{M_2 \lambda_3} + d_{\lambda_2 \lambda_3})\delta_{\mathrm{EoS}}\bigr].
  \label{eq:M2_from_lam2_via_lam3}
\end{equation}
Assuming that the magnitudes of $d_{M_2 \lambda_2}, d_{M_2 \lambda_3}$, and $d_{\lambda_2 \lambda_3}$ are approximately the same,
this may explain the discrepancy in the fractional differences among the three relations.
That is, a large factor of 7 in \cref{eq:lam3_from_lam2} is suppressed, and \cref{eq:M2_from_lam2_via_lam3} becomes consistent with \cref{eq:M2_from_lam2}.

That said, because the coefficients $d$ differ across pairs of quantities, a larger ratio of the power of $C$ does not necessarily cause a larger maximum fractional difference. For example, if we compare the relations $\overline{M}_2(\overline{\lambda}_{\ell_\lambda})$ and their inverses $\overline{\lambda}_{\ell_\lambda}(\overline{M}_2)$ for ${\ell_\lambda}=2, 3$, and $4$, the ratios of the power of $C$ are 5, 7, and 9, respectively. Yet, their maximum fractional differences differ by factors of 8.2, 5.5, and 6.2, respectively, showing no clear dependence on this power. Therefore, the power of $C$ provides only a partial explanation for the degree of universality. In \cref{sec:bh_limit_explanation}, we discuss the influence of different behaviors in the black-hole limit on the maximum fractional difference as another partial explanation of the degree of universality.

\section{Analytic universal relations from the generalized Tolman model in the Newtonian limit}
\label{sec:analytic_understanding}

To analytically understand  the numerical trends of the universal relations found in \cref{section:results_and_discussions}, we now develop an analytic treatment based on the generalized Tolman model~\cite{Chan2014-bp}.
We first calculate the spin multipoles and tidal deformabilities for arbitrary order $\ell$ in the Newtonian limit of this model. We then derive the relations between these quantities by eliminating compactness $C$ and investigate the trends underlying them.

\subsection{Newtonian calculation of the spin multipoles and tidal deformabilities}
\label{sec:analytical_calc}

We calculate $\overline{M}_\ell,\overline{S}_\ell,\overline{\lambda}_{\ell}$, and $\overline{\sigma}_{\ell}$ assuming the Newtonian limit, $C\to0$. In general relativity, the relative deviation from the Newtonian limit is expected to be of the order of $C=M_*/R_*\sim \mathcal{O}(0.1)$, bounded above by Buchdahl's limit of $4/9$ (e.g., Ref.~\cite{F1985-ue}), or the causal limit of $\sim 0.36$~\cite{Haensel2006-pz}.

We adopt a generalized Tolman model for the stellar structure~\cite{Chan2014-bp},
\begin{equation}
\label{formula:generalized_Tolman_model}
\rho(r,\delta) = \rho_c \left[1-\delta \left(\frac{r}{R_*}\right)^2\right],
\end{equation}
where $\delta \in [0,1]$ effectively characterizes the equation-of-state variation and $\rho$ is the rest-mass density, which is identical to the energy density $e$ in the Newtonian limit (in geometrized units).
The incompressible limit $\delta=0$ is often taken as an idealization for quark stars in the Newtonian limit. This idealization breaks down in the relativistic regime with $C \gtrsim 0.1$, or $M_{*} \gtrsim 1.0 \ M_{\odot} $, because strong gravity makes matter condense toward the stellar center.
For its simplicity, expansion around $\delta=0$ is also often used for neutron stars to analytically estimate spin multipoles and tidal deformabilities within Newtonian theory~\cite{Chan2014-bp,Sham2015-uu}.
On the other hand, the original Tolman VII model with $\delta = 1$ gives a reasonable description of a realistic neutron-star profile~\cite{Chan2014-bp,Jiang2019-prd,Tsui2005-prl,Tsui2005-apj,Tsui2006-prd}. We briefly mention the validity of this expansion in \cref{sec:results_and_discussions_II}.

In the Newtonian limit, the equations governing $M(r)$ and $P(r)$ are simplified as
\begin{align}
        \frac{dM}{dr}&=4\pi \rho r^2 , \label{eq:M_P_ODE_Newton_M}\\
        \frac{dP}{dr}&= -\frac{\rho M}{r^2}. \label{eq:M_P_ODE_Newton_P}
\end{align}
When we substitute \cref{formula:generalized_Tolman_model} into these equations, $M(r)$ and $P(r)$ can be solved analytically. Their explicit forms are presented in \cref{section:Other_analytical_formulas_for_parameters}.

\subsubsection{Analytic form of $\overline{M}_\ell$ and $\overline{S}_\ell$}
\label{sec:analytic_calculation_methodII}

The Geroch--Hansen spin multipole moments defined in stationary, axisymmetric and asymptotically flat spacetime~\cite{Geroch1970-mi,Hansen1974-vt} reduce in the Newtonian limit to~\cite{Ryan1997-op}
\begin{align}
M_{\ell} & =2 \pi \int_0^\pi \int_0^{R_*(\theta)} \rho(r, \theta) P_{\ell}(\cos \theta) \sin \theta d \theta r^{\ell+2} d r , \label{formula:moment_first_formula_M}\\
S_{\ell} & =\frac{4 \pi \Omega_*}{\ell+1} \int_0^\pi \int_0^{R_*(\theta)} \rho(r, \theta) \frac{d P_{\ell}(\cos \theta)}{d \cos \theta} \sin ^3 \theta d \theta r^{\ell+3} d r, \label{formula:moment_first_formula_S}
\end{align}
where $P_\ell (\cos \theta)$ is the Legendre polynomial and $\Omega_*$ is the spin angular velocity of the star.
When the reflection symmetry at the equator $\theta=\pi/2$ holds, we have $M_{2m+1}=S_{2m}=0$ for non-negative integer $m$.

Because the generalized Tolman model in \cref{formula:generalized_Tolman_model} is for a spherically symmetric configuration, it cannot by itself describe the rotational deformation that sources the spin multipoles $M_\ell$ and $S_\ell$. We thus need an additional assumption on the shape of the rotating star.
We employ the ellipsoidal isodensity approximation of Ref.~\cite{Lai1993-cy}, in which (1) the isodensity surfaces are self-similar
ellipsoids, and (2) the density profile
as a function of the isodensity radius is identical to that of a
spherically symmetric configuration of the same volume.
If we define $a_1$ and $a_3$ as the semi-major axis (in the $x,y$-directions) and the semi-minor axis (in the $z$-direction) of the spheroid, respectively, the eccentricity is given by $\varepsilon=\sqrt{1-(a_3^2/a_1^2)}$, and the geometric mean radius of the star can be expressed as $R_*=(a_1^2a_3)^{1/3}=a_1(1-\varepsilon^2)^{1/6}$.
Here, $\varepsilon$ parametrizes the strength of the rotation, with $\varepsilon\to0$ corresponding to the static and spherical limit.

To incorporate the ellipsoidal isodensity approximation, we define a new radial coordinate $\tilde{r}$ such that the surfaces of constant $\tilde{r}$ coincide with the isodensity surfaces, given by $x^i=\tilde{r}\Theta(\mu)n^i$, where $\mu\coloneq\cos\theta$~\cite{Stein2013-rk}.
Here, $n^i=(\sin\theta\cos\phi, \sin\theta\sin\phi, \cos\theta)$ is a unit vector and $\Theta(\mu)$ is
\begin{equation}
  \label{eq:Theta_isodensity}
  \Theta(\mu) \coloneq \sqrt{\frac{1-\varepsilon^2}{1-\varepsilon^2(1-\mu^2)}}.
\end{equation} Substituting this coordinate system into \cref{formula:moment_first_formula_M,formula:moment_first_formula_S}, we can decouple the radial and angular integrals as
\begin{align}
M_{\ell} & =2 \pi \mathcal{I}_{\ell,3} \mathcal{R}_\ell , \label{formula:moment_isodens_formula_M}\\
S_{\ell} & =\frac{4 \pi \ell\Omega_*}{2\ell+1}  (\mathcal{I}_{\ell-1,5}-\mathcal{I}_{\ell+1,3})\mathcal{R}_{\ell+1}, \label{formula:moment_isodens_formula_S}
\end{align}
where~\cite{Stein2013-rk,Chatziioannou2014-ws}
\begin{align}
\mathcal{R}_{\ell} & \coloneq \int^{a_1}_0 \rho(\tilde{r}) \tilde{r}^{\ell+2} d\tilde{r} , \label{formula:RintegIinteg_R}\\
\mathcal{I}_{\ell,k} & \coloneq \int^{+1}_{-1} \Theta(\mu)^{\ell+k}P_\ell(\mu) d\mu , \label{formula:RintegIinteg_I}\\
 \Omega_*(\varepsilon)^2&=\frac{9}{4} \frac{\mathcal{F}(\varepsilon)^2}{\left(1-\varepsilon^2\right)^{5 / 6} \mathcal{R}_2} \int_0^{R_*} P r^2 d r , \label{formula:RintegIinteg_Omega}\\
\mathcal{F}(\varepsilon) & = {\left[-6 \varepsilon^{-2}\left(1-\varepsilon^2\right)\right.} \notag\\*
& \left.+2 \varepsilon^{-3}\left(1-\varepsilon^2\right)^{1 / 2}\left(3-2 \varepsilon^2\right) \arcsin (\varepsilon)\right]^{1 / 2} . \label{formula:RintegIinteg_F}
\end{align}
Inserting \cref{eq:Theta_isodensity},
we obtain, for even and odd $\ell$ respectively,%
\footnote{
Here we used Eq.~(7.226.3) of Ref.~\cite{Gradshteyn2007-jv}:
\begin{equation}
    \int_{-1}^{1}\frac{P_{2m}(\mu)\,d\mu}{(1+p\mu^2)^{m+3/2}}
=\frac{2(-p)^m}{(2m+1)(1+p)^{m+1/2}},
\end{equation}
which holds for a non-negative integer $m$, with $p=\varepsilon^2/(1-\varepsilon^2)$.
Therefore,
\cref{formula:Il3} (\cref{formula:Ilmin5minIlplu3}) holds only for even (odd) $\ell$.
  This limitation reflects the fact that $M_{2m+1}=S_{2m}=0$ for integers $m\geq0$ due to the reflection symmetry about $\theta =\pi/2$, which is assumed when we adopt the ellipsoidal isodensity approximation.
  }
  \begin{align}
\mathcal{I}_{\ell,3}&=(-1)^{\ell/2} \frac{2 \sqrt{1-\varepsilon^2} \varepsilon^{\ell}}{\ell+1},\label{formula:Il3}\\
  \mathcal{I}_{\ell-1,5}-\mathcal{I}_{\ell+1,3}&= (-1)^{(\ell-1)/2}  \frac{2 (2 \ell+1) \sqrt{1-\varepsilon^2} \varepsilon^{\ell-1}}{\ell (\ell+2)}.\label{formula:Ilmin5minIlplu3}
  \end{align}

 When we work within the slow-rotation approximation and keep only the leading-order contribution in $\varepsilon$, each moment is described by a single power of $C$ with coefficients determined by $\ell$ and $\delta$.
The resulting dimensionless spin multipoles are
\begin{widetext}
\begin{align}
\overline{M}_\ell &= (-1)^{\ell/2}\frac{M_\ell}{M_*^{\ell+1} \chi^\ell} \notag\\* &= \frac{5 (-1)^\ell 2^{-3 \ell/2} 3^{\frac{\ell}{2}+1} 7^\ell [3 \delta +(\delta -1) \ell-5]}{(3 \delta -5) (\ell+1) (\ell+3) (\ell+5)} C^{-\ell/2} \left(\frac{3 \delta -5}{5 \delta -7} \sqrt{\frac{15 \delta ^2-46 \delta +35}{7 \delta ^2-24 \delta +21}}\right)^{\ell} , \label{eq:Mlbar_Slbar_GTolman_M}\\
\overline{S}_\ell &= (-1)^{(\ell-1)/2}\frac{S_\ell}{M_*^{\ell+1} \chi^\ell}\notag\\* &= -\frac{5 (-1)^\ell 2^{-\frac{3}{2} (\ell-1)} 3^{\frac{\ell+1}{2}} 7^\ell [4 \delta +(\delta -1) \ell-6]}{(3 \delta -5) (\ell+2) (\ell+4) (\ell+6)} C^{-(\ell-1)/2} \sqrt{\frac{7 \delta ^2-24 \delta +21}{15 \delta ^2-46 \delta +35}} \left(\frac{3 \delta -5}{5 \delta -7} \sqrt{\frac{15 \delta ^2-46 \delta +35}{7 \delta ^2-24 \delta +21}}\right)^{\ell}. \label{eq:Mlbar_Slbar_GTolman_S}
\end{align}
\end{widetext}
The explicit formulas of the intermediate quantities ($M(r)$, $P(r)$, $\mathcal{R}_\ell$, $M_\ell$, $S_\ell$, $\chi$, and $\Omega_*$) are given in \cref{section:Other_analytical_formulas_for_parameters}.
Although the physical spin multipoles satisfy $M_{2m+1}=S_{2m}=0$, the expressions in \cref{eq:Mlbar_Slbar_GTolman_M,eq:Mlbar_Slbar_GTolman_S} for $\overline{M}_\ell$ and $\overline{S}_\ell$, respectively, initially derived for even and odd $\ell$, remain finite for arbitrary real $\ell$. We evaluate these expressions at general $\ell$, which yields nonzero $\overline{M}_{2m+1}$ and $\overline{S}_{2m}$. We recall that they do not represent physical spin multipoles and serve only as mathematical inputs to the relations below.

\subsubsection{Analytic form of $\overline{\lambda}_{\ell}$ and $\overline{\sigma}_{\ell}$}
For electric-type tidal deformation,
the equation for the variable $y^{\text{(e)}}_\ell$ at leading order
in $C=M_*/R_*$ is given by~\cite{Damour2009-ic,Chan2014-bp,Kyutoku2026-mh}%
\begin{equation}
  \label{eq:h2tidODE_Newton}
0 = r \frac{d y^{\text{(e)}}_\ell}{d r}+\bigl(y^{\text{(e)}}_\ell\bigr)^2+y^{\text{(e)}}_\ell
 -\ell (\ell+1) +\frac{4\pi r^2 \rho}{dP/d\rho},
\end{equation}
with $y^{\text{(e)}}_\ell(r= 0) = \ell$.
The solution at the surface $y^{\text{(e)}}_{\ell*}=y^{\text{(e)}}_{\ell}(R_*)$ for the generalized Tolman model can be derived analytically as~\cite{Chan2014-bp}
\begin{equation}
  \label{formula:yltidsolutionNewt}
y^{\text{(e)}}_{\ell*}=\ell-\frac{6\delta\, {}_2F_1(a+1,b+1;d+1;3\delta/5)}{(2\ell+3){}_2F_1(a,b;d;3\delta/5)}-\frac{15(1-\delta)}{5-3\delta},
\end{equation}
where $_2F_1(a,b;d;3\delta/5)$ is the hypergeometric function,
\begin{align}
       a&=\frac{1+2\ell-\Xi}{4} , \label{eq:hl_hypergeometric_param_a}\\
       b&=\frac{1+2\ell+\Xi}{4} , \label{eq:hl_hypergeometric_param_b}\\
        \Xi&=\sqrt{4\ell^2+4\ell+41} , \label{eq:hl_hypergeometric_param_Xi}\\
         d&=\frac{3}{2}+\ell, \label{eq:hl_hypergeometric_param_d}
\end{align}
and the third term in \cref{formula:yltidsolutionNewt} arises from the density discontinuity.
The final form of $\overline{\lambda}_{\ell}$ is given by
\begin{equation}
    \label{formula:lambdal_GTolman_sol}
      \overline{\lambda}_{\ell}=\frac{1}{(2\ell-1)!!C^{2\ell+1}}\frac{\ell-y^{\text{(e)}}_{\ell*}}{\ell+1+y^{\text{(e)}}_{\ell*}}.
\end{equation}

Since the magnetic-type tidal deformability $\overline{\sigma}_{\ell}$ vanishes in the strict Newtonian limit, as verified below, we need to retain terms up to next-to-leading order in $C$ in the equation for the variable $y_\ell^{\text{(m)}}$,
\begin{equation}
\label{eq:psi_ell_tidODE_Newton}
  \begin{split}
 0 &= r \frac{d y^{\text{(m)}}_\ell}{d r}+\bigl(y^{\text{(m)}}_\ell\bigr)^2-y^{\text{(m)}}_\ell
 +\left(\frac{2M}{r}-4 \pi r^2 \rho\right) y^{\text{(m)}}_\ell \\
 &- \ell(\ell+1)\left(1+\frac{2M}{r}\right) +\frac{6M}{r} -4\pi r^2 \rho,
\end{split}
\end{equation}
with $y^{\text{(m)}}_\ell(r= 0) = \ell+1$.
Using the surface value $y^{\text{(m)}}_{\ell*}=y^{\text{(m)}}_\ell(R_*)$,
the dimensionless magnetic-type tidal deformability $\overline{\sigma}_{\ell}$ can be expressed, to next-to-leading order in $C$, as
\begin{equation}
\label{formula:sigmal_GTolman_sol}
    \begin{split}
      \overline{\sigma}_{\ell}&=-\frac{\ell -1}{4(\ell+2)(2\ell-1)!!C^{2\ell+1}}\\
     &\times \frac{(y^{\text{(m)}}_{\ell*}-\ell-1)-C(\ell^2-4)/\ell}{y^{\text{(m)}}_{\ell*} + \ell}.
    \end{split}
\end{equation}
In the Newtonian limit, \cref{eq:psi_ell_tidODE_Newton} becomes
$0 = r {d y^{\text{(m)}}_\ell}/{d r}+\bigl(y^{\text{(m)}}_\ell\bigr)^2-y^{\text{(m)}}_\ell- \ell(\ell+1)$ and we obtain $y^{\text{(m)}}_\ell=\ell+1$ and $\overline{\sigma}_{\ell}=0$.
This vanishing reflects the genuinely relativistic nature of the magnetic-type tidal deformation.
We therefore expand the equation up to first order in $C$ to derive
  \begin{equation}
\label{formula:psi_ell_analy_sol}
    \begin{split}
   y^{\text{(m)}}_{\ell*}&=\ell+1\\
   &\quad+\frac{ (\ell+2) \left[9 \delta +4 (3 \delta -5) \ell^2+8 (3 \delta -5)
   \ell+25\right]}{(3 \delta -5) (2 \ell+3) (2 \ell+5)}C.
       \end{split}
\end{equation}
We obtain $\overline{\sigma}_{\ell}$ by inserting \cref{formula:psi_ell_analy_sol} into \cref{formula:sigmal_GTolman_sol}.
Hereafter, we only keep the leading non-vanishing order in $C$ in \cref{formula:sigmal_GTolman_sol}.
Since the numerator of \cref{formula:sigmal_GTolman_sol} is proportional to $C$, the derived $ \overline{\sigma}_{\ell}$ is proportional to $ C^{-2\ell}$, higher by $C$ than $\overline{\lambda}_\ell$.

\subsection{Universal relations for the generalized Tolman model}
\label{sec:results_and_discussions_II}
With these analytic expressions for the dimensionless spin multipoles and tidal deformabilities, we now study relations among these quantities, in particular the degrees of universality.
We keep the subscript convention for the multipole orders introduced in \cref{sec:UR_various_params}.
For the magnetic-type tidal deformabilities, we use $|\overline{\sigma}_{\ell_\sigma}|$ in the relations below.
By eliminating $C$ from \cref{eq:Mlbar_Slbar_GTolman_M,eq:Mlbar_Slbar_GTolman_S,formula:lambdal_GTolman_sol,formula:sigmal_GTolman_sol}, relations among $\overline{M}_{\ell_M},\overline{S}_{\ell_S},\overline{\lambda}_{\ell_\lambda}$ and $\overline{\sigma}_{\ell_\sigma}$ are obtained as
\begin{align}
R_{M\lambda}(\delta,\ell_M,\ell_\lambda)& \coloneq (\overline{M}_{\ell_M})^{-2/\ell_M} (\overline{\lambda}_{\ell_\lambda})^{1/(2\ell_\lambda+1)} \notag\\*
&=D_{M \lambda}\bigl[1+d_{M \lambda} \delta\bigr] + \mathcal{O}(\delta^2), \label{formula:analytical_relations_not_explicit_RMlam}\\
R_{S\lambda}(\delta,\ell_S,\ell_\lambda)&\coloneq(\overline{S}_{\ell_S})^{-2/(\ell_S-1)} (\overline{\lambda}_{\ell_\lambda})^{1/(2\ell_\lambda+1)} \notag\\*
&=D_{S \lambda}\bigl[1+d_{S \lambda} \delta\bigr] + \mathcal{O}(\delta^2), \label{formula:analytical_relations_not_explicit_RSlam}\\
R_{M\sigma}(\delta,\ell_M,\ell_\sigma)&\coloneq(\overline{M}_{\ell_M})^{-2/\ell_M} (\overline{\sigma}_{\ell_\sigma})^{1/(2\ell_\sigma)} \notag\\*
&=D_{M \sigma}\bigl[1+d_{M \sigma} \delta\bigr] + \mathcal{O}(\delta^2), \label{formula:analytical_relations_not_explicit_RMsig}\\
R_{S\sigma}(\delta,\ell_S,\ell_\sigma)&\coloneq(\overline{S}_{\ell_S})^{-2/(\ell_S-1)} (\overline{\sigma}_{\ell_\sigma})^{1/(2\ell_\sigma)} \notag\\*
&=D_{S \sigma}\bigl[1+d_{S \sigma} \delta\bigr] + \mathcal{O}(\delta^2)\,. \label{formula:analytical_relations_not_explicit_RSsig}
\end{align} Each of the $R$ quantities defined above is a function of the multipole orders $\ell$ and the equation-of-state parameter $\delta$.
The second line of each equation is obtained through a Taylor expansion around $\delta=0$ (incompressible limit) as done in Ref.~\cite{Chan2014-bp}.
As in \cref{eq:M2lam2_universality}, $\delta$ is the sole parameter that controls the equation-of-state dependence while $d$ characterizes the magnitude of the relative equation-of-state variation in each relation. For completeness, we also present other combinations as well as explicit formulas of $d$ in \cref{section:Other_analytic_relations}.

\begin{figure*}[tp]
\centering
\includegraphics[width=\textwidth]{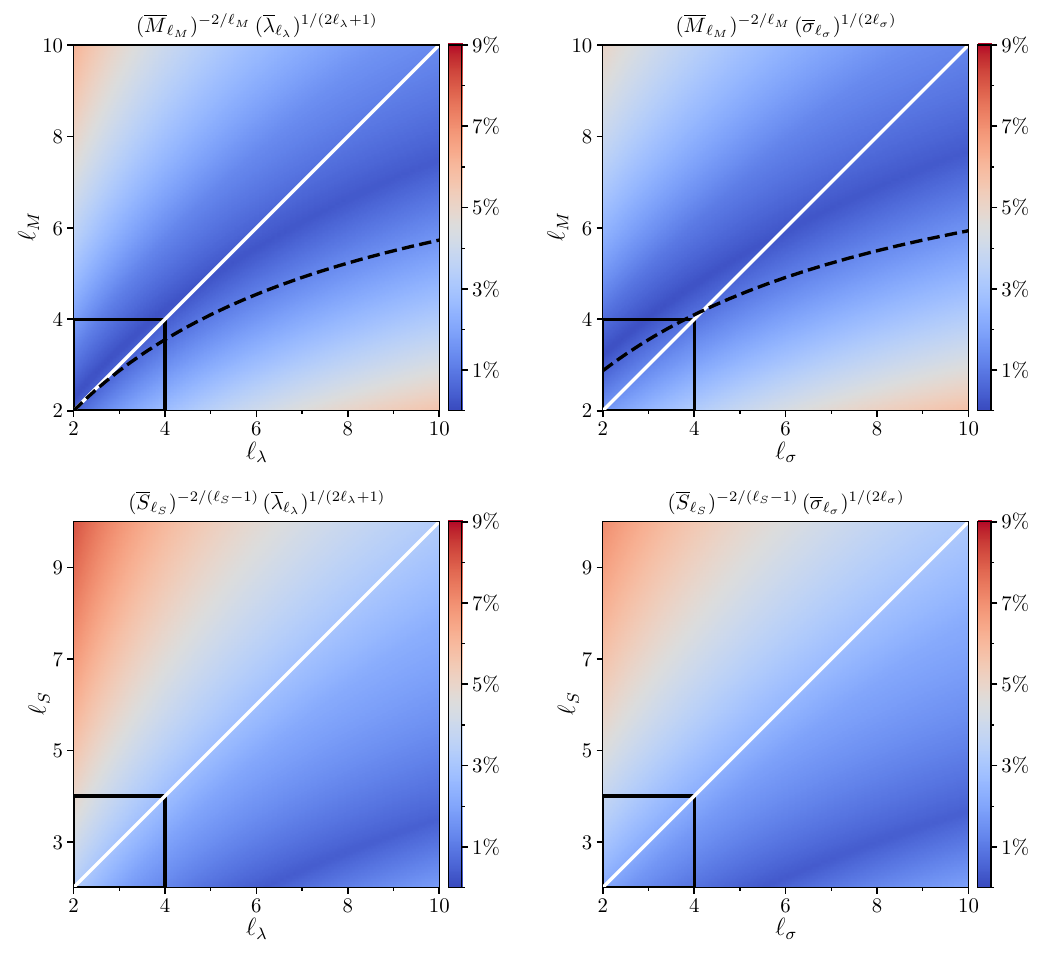}
\caption{
The $\overline{M}_{\ell_M}(\overline{\lambda}_{\ell_\lambda})$ (top-left), $\overline{M}_{\ell_M} (\overline{\sigma}_{\ell_\sigma})$ (top-right), $\overline{S}_{\ell_S} (\overline{\lambda}_{\ell_\lambda})$ (bottom-left), and $\overline{S}_{\ell_S} (\overline{\sigma}_{\ell_\sigma})$ (bottom-right) relations calculated analytically for the generalized Tolman model in the Newtonian limit up to $\ell = 10$.
The vertical and horizontal axes show the order of spin multipoles and of tidal deformabilities, respectively.
The white solid line shows the diagonal.
The color map shows the maximum fractional difference in \cref{formula:fractional_difference_definition_analytic_relation}, using the formula without Taylor expansion.
The black dashed curves correspond to $d_{M\lambda}=0$ and $d_{M\sigma}=0$ in \cref{formula:analytical_relations_not_explicit_RMlam,formula:analytical_relations_not_explicit_RMsig}, that is, the equation-of-state insensitivity at first order in $\delta$ after Taylor expansion around $\delta=0$.
The corresponding curves for the bottom panels ($d_{S\lambda}=0$ and $d_{S\sigma}=0$) do not appear in the $\ell \le 10$ region depicted here.
The black square encloses the region $\ell\leq 4$ investigated numerically in \cref{sec:UR_various_params}.
We show the other six relations in~\cref{section:Other_analytic_relations}.
}
\label{fig:Mllaml_analytic_relation_combined}
\end{figure*}

The color map presented in the top-left panel of \cref{fig:Mllaml_analytic_relation_combined} shows the maximum fractional difference across all the values of $\delta$, i.e., all the equations of state, of the analytic $\overline{M}_{\ell_M}(\overline{\lambda}_{\ell_\lambda})$ relation,
\begin{equation}
\label{formula:fractional_difference_definition_analytic_relation}
 \max_{p} \frac{|R_{M\lambda}(\delta=p)-\langle R_{M\lambda}\rangle|}{\langle R_{M\lambda}\rangle},
\end{equation}
where the average over $\delta$ is defined by
\begin{equation}
\langle R_{M\lambda}\rangle \coloneq \frac{1}{N}\sum_{k=0}^{N-1} R_{M\lambda}\left(\delta=\frac{k}{N-1}\right).
\end{equation}
Here, $k$ runs over $N=11$ uniformly spaced points $\delta=0, 0.1,\ldots,1.0$, and we have checked that the result is insensitive to the sampling step.
We used the first line of each relation in \cref{formula:analytical_relations_not_explicit_RMlam,formula:analytical_relations_not_explicit_RSlam,formula:analytical_relations_not_explicit_RMsig,formula:analytical_relations_not_explicit_RSsig}, namely the expression before Taylor expansion, to draw the color map.
The black dashed line shows the relation
which gives $d_{M\lambda}=0$  in \cref{formula:analytical_relations_not_explicit_RMlam}, that is, the equation-of-state-insensitive relation at first order in $\delta$ after Taylor expansion around $\delta=0$.
Specifically, this curve is expressed as (see \cref{eq:d1_coefficients_GTolman_Mlam})
\begin{equation}
\label{eq:d1Mlam_zero_condition}
(\ell_M-9)(\ell_\lambda+5)+49=0.
\end{equation}
This dashed curve does not necessarily coincide with the locus of lowest maximum fractional difference in the color map,
because the former is obtained from a Taylor expansion around the incompressible limit. $\ell_M$ can only take positive, even numbers due to equatorial symmetry, and only the four lowest values ($\ell_M=2,4,6,8$) can satisfy \cref{eq:d1Mlam_zero_condition}. Because $d_{M\lambda}$ is not proportional to $(\ell_M-\ell_\lambda)$, unlike the relation between the $f$-mode frequencies and tidal deformabilities studied in Ref.~\cite{Chan2014-bp}, the equation-of-state dependence in the $\overline{M}_{\ell_M}(\overline{\lambda}_{\ell_\lambda})$  relation does not vanish at $\mathcal{O}(\delta)$ for the diagonal combination of $\ell_M = \ell_\lambda$, except for $\ell_M=\ell_\lambda=2$.

Nevertheless, if we focus on the lower-order region of $\ell_M \leq 6$ and $\ell_\lambda \leq 6$, near-diagonal relations with $\ell_M \approx \ell_\lambda$ are found to be close to universal.
The region with smaller maximum fractional differences (the blue region of the color map) stays close to the exact diagonal.
The Taylor expansion coefficient $d_{M \lambda}$ vanishes exactly at $\ell_M=\ell_\lambda=2$, making this diagonal relation the most universal.
This trend is consistent with the numerical results in \cref{sec:UR_various_params}.
That is, the $\overline{M}_2(\overline{\lambda}_{\ell_\lambda})$ relation is most accurate for $\ell_\lambda=2$ and becomes less accurate as $\ell_\lambda$ increases, i.e., the universality becomes less accurate in the order of $\overline{M}_2(\overline{\lambda}_2)$, $\overline{M}_2(\overline{\lambda}_3)$, $\overline{M}_2(\overline{\lambda}_4)$.
Similarly, the $\overline{M}_4(\overline{\lambda}_{\ell_\lambda})$ relation is most accurate for $\ell_\lambda=4$ and becomes less accurate as $\ell_\lambda$ decreases, i.e., the universality deteriorates in the order of $\overline{M}_4(\overline{\lambda}_4)$, $\overline{M}_4(\overline{\lambda}_3)$, $\overline{M}_4(\overline{\lambda}_2)$.
The Taylor expansion coefficient $d_{M\lambda}$ also vanishes (the black dashed line) close to the diagonal case, $\ell_\lambda=\ell_M$ (white solid line).

The trend is, however, gradually lost at higher $\ell_M$ and $\ell_\lambda$, where the black dashed line deviates from the diagonal.
For $\ell_M\geq 10$, no $\ell_\lambda$ satisfies $d_{M\lambda}=0$, so the leading-order equation-of-state dependence can no longer be cancelled and the equation-of-state variation of these universal relations remains at $\mathcal{O}(\delta)$. This does not by itself imply that no equation-of-state-insensitive relation exists at $\ell_M\geq 10$. It only means that the $\mathcal{O}(\delta)$ cancellation is unavailable.
Like the black dashed line, the blue region of the color map deviates from the diagonal white solid line, although mildly,
indicating that near-diagonal relations are no longer more universal than the others in the high-$\ell$ region.
This high-$\ell$ behavior is difficult to verify directly by fully relativistic numerical calculations, because those for high-order $\overline{M}_{\ell_M}$ are theoretically demanding (see \cref{section:spin_perturbation} and also Refs.~\cite{Conde-Ocazionez2025-mg,Conde-Ocazionez2026-vt}).
Gravitational-wave applications are also unrealistic given the sensitivity of current and next-generation detectors.
Nonetheless, such a higher-order regime could be of theoretical interest for understanding the structural origin of the universal relations.

The trend of the $\overline{M}_{\ell_M}(\overline{\sigma}_{\ell_\sigma})$ relations shown in the top-right panel of~\cref{fig:Mllaml_analytic_relation_combined} resembles that of the $\overline{M}_{\ell_M}(\overline{\lambda}_{\ell_\lambda})$ relations and is also consistent with numerical results in \cref{sec:UR_various_params}. The black dashed curve, which indicates the equation-of-state insensitivity at first order in $\delta$ around $0$, is given by
\begin{equation}
\label{eq:d1Msig_zero_condition}
(\ell_M-9)(\ell_\sigma+6)+49=0,
\end{equation}
which shares a common factor of $(\ell_M - 9)$ with \cref{eq:d1Mlam_zero_condition}.
A comparison in the low-$\ell$ region reveals that the most universal region (the blue region or the black dashed curve) for the $\overline{M}_{\ell_M}(\overline{\sigma}_{\ell_\sigma})$ relation shifts toward larger values of $\ell_M$ compared with the $\overline{M}_{\ell_M}(\overline{\lambda}_{\ell_\lambda})$ case. Due to this shift, for $\ell_\sigma=2, 3,$ and $4$, the $\overline{M}_2(\overline{\sigma}_{\ell_\sigma})$ relations exhibit a larger maximum fractional difference than the corresponding $\overline{M}_2(\overline{\lambda}_{\ell_\lambda})$ relations, while the $\overline{M}_4(\overline{\sigma}_{\ell_\sigma})$ relations exhibit a smaller one.
This comparison is also consistent with our numerical results.

The bottom-left panel of \cref{fig:Mllaml_analytic_relation_combined} shows the $\overline{S}_{\ell_S}(\overline{\lambda}_{\ell_\lambda})$ relations.
The curve for which the coefficient $d_{S\lambda}$ of the leading equation-of-state-dependent term in the relations vanishes is given by
\begin{equation}
\label{eq:d1Slam_zero_condition}
(\ell_S-4)(\ell_\lambda+5)+35=0,
\end{equation}
which shares a common factor of $(\ell_\lambda+5)$ with \cref{eq:d1Mlam_zero_condition}.
This curve
lies far from the diagonal $\ell_\lambda=\ell_S$ line and cannot be seen in~\cref{fig:Mllaml_analytic_relation_combined}, and only $\ell_S=3$ admits $d_{S\lambda}=0$ at $\ell_\lambda=30 \gg 3$.
The maximum fractional difference (color map) shows similar behavior, with the most universal region being relatively closer to the diagonal region than the $d_{S\lambda} = 0$ curve.
This trend is consistent with the numerical result of \cref{sec:UR_various_params}, in which the $\overline{S}_3(\overline{\lambda}_2)$, $\overline{S}_3(\overline{\lambda}_3)$, and $\overline{S}_3(\overline{\lambda}_4)$ relations improve in their universality in this order. In the high-$\ell_S$ region,
the equation-of-state dependence of the $\overline{S}_{\ell_S}(\overline{\lambda}_{\ell_\lambda})$ relations decreases monotonically with $\ell_\lambda$.

The trend of the $\overline{S}_{\ell_S}(\overline{\sigma}_{\ell_\sigma})$ relations resembles that of the $\overline{S}_{\ell_S}(\overline{\lambda}_{\ell_\lambda})$ ones, as shown in the bottom-right panel of \cref{fig:Mllaml_analytic_relation_combined}.
The curve for which the first-order-in-$\delta$ coefficient $d_{S\sigma}$ vanishes is given by
\begin{equation}
\label{eq:d1Ssig_zero_condition}
(\ell_S-4)(\ell_\sigma+6)+35=0,
\end{equation}
and only $\ell_S=3$ admits $d_{S\sigma}=0$ with $\ell_\sigma=29 \gg 3$.
Accordingly, the black dashed curve is not shown in the bottom-right panel of~\cref{fig:Mllaml_analytic_relation_combined}.
Our numerical results follow this trend, although $\overline{S}_3(\overline{\sigma}_3)$ shows a slightly smaller maximum fractional difference than $\overline{S}_3(\overline{\sigma}_4)$.
A quantitative comparison reveals that $\overline{S}_3(\overline{\sigma}_{\ell_\sigma})$ is more universal than $\overline{S}_3(\overline{\lambda}_{\ell_\lambda})$.
This is also consistent with the numerical results presented in \cref{section:results_and_discussions}.
These results demonstrate that Newtonian analytic calculations using the generalized Tolman model can reproduce the overall trends of the universal relations derived from fully relativistic numerical calculations, at least in the low-$\ell$ regime, providing a computationally efficient tool to investigate the universality.

 Before concluding this section, we comment on the expansion about $\delta=1$
  instead of $\delta=0$. This analysis is motivated by the fact that $\delta=1$ describes the neutron-star density profile better~\cite{Chan2014-bp,Jiang2019-prd,Tsui2005-prl,Tsui2005-apj,Tsui2006-prd}.
  For all relations investigated with the generalized Tolman model in the Newtonian limit, including those shown in \cref{section:Other_analytic_relations}, we found the coefficients of $(\delta-1)$ to vanish exactly for all $\ell_M, \ell_S, \ell_\lambda$, and $\ell_\sigma$.
  The leading equation-of-state dependence thus appears at second order in $(\delta-1)$. These second-order coefficients are typically larger by an order of magnitude than the first-order coefficients $d_{M\lambda}$, $d_{S\lambda}$, $d_{M\sigma}$, and $d_{S\sigma}$ of the expansion about $\delta=0$. More importantly, their dependence on multipole orders does not follow that of the maximum fractional differences found in \cref{section:results_and_discussions}.
Therefore, in Newtonian analytic calculations, the expansion about $\delta=0$ reproduces more accurately the $\ell$ dependence of the maximum fractional differences obtained from the fully relativistic numerical calculations than the expansion about $\delta=1$.
This is consistent with the suggestion that the universality originates from incompressibility~\cite{Yagi2014-wg,Sham2015-uu,Katagiri2025-on,Kyutoku2025-xl,Kyutoku2026-mh}.

\section{Conclusions and discussion}
\label{sec:conclusion}
In this study, we calculated not only the leading ($\ell=2$) but also higher-order ($\ell=3$ and $4$) spin-induced multipole moments (spin multipoles) and tidal deformabilities of both electric and magnetic types, and evaluated the maximum fractional differences of the universal relations among them presented in \cref{tab:universal_relation_errors_color_without_poly}. The maximum fractional differences are $1\%$--$2\%$ for several relations, which are thus expected to be useful in future gravitational-wave observations. Notable examples are $\overline{S}_3(\overline{\lambda}_{\ell_\lambda})$, $\overline{M}_2(\overline{S}_3)$, $\overline{M}_2(\overline{M}_4)$
and $\overline{M}_2(\overline{\lambda}_{\ell_\lambda})$
relations (see \cref{fig:S3_lam_relation,fig:M2_lam_relation,fig:M2_S3M4_relation}).

Among the relations with maximum fractional differences below $10\%$, $\overline{M}_{\ell_M} (\overline{\lambda}_{\ell_\lambda})$, $\overline{\mathcal{M}}_{\ell} (\overline{\sigma}_{\ell_\sigma})$, $\overline{\lambda}_{\ell_\lambda} (\overline{\sigma}_{\ell_\sigma})$, $\overline{\sigma}_3 (\overline{\lambda}_{\ell_\lambda})$ and $\overline{\sigma}_4 (\overline{\lambda}_{\ell_\lambda})$ relations show the diagonal trend,
where $\overline {\mathcal{M}}_\ell = \overline{M}_2, \overline{S}_3$, and $\overline{M}_4$. That is, the relations with equal order $\ell$ give smaller maximum fractional differences than those with unequal order. In contrast, the $\overline{S}_3 (\overline{\lambda}_{\ell_\lambda})$, $\overline{\lambda}_3 (\overline{\mathcal{M}}_\ell)$, $\overline{\lambda}_4 (\overline{\mathcal{M}}_\ell)$,
$\overline{\sigma}_4(\overline{\mathcal{M}}_\ell)$ and $\overline{\sigma}_2 (\overline{\lambda}_{\ell_\lambda})$ relations violate this diagonal trend. In particular, $\overline{S}_3(\overline{\lambda}_{\ell_\lambda})$ becomes more universal for higher orders of $\overline{\lambda}_{\ell_\lambda}$. Still, the diagonal relation is reasonably equation-of-state insensitive even for these exceptions.

Relations among $\overline{\sigma}_{\ell_\sigma}$ tend to give smaller maximum fractional differences than those among $\overline{\lambda}_{\ell_\lambda}$.
This may be explained by the fact that magnetic-type, odd-parity metric perturbations do not induce matter perturbations.
There are also some exceptions to this trend, notable ones being the $\overline{M}_2(\overline{\lambda}_{\ell_\lambda})$ relations.

In general, $y(x)$ and $x(y)$ relations give different values of the maximum fractional differences (e.g., \cref{fig:M2lam2_lam2M2_relation}).
It can be analytically shown that, if $x \sim C^a$ and  $y \sim C^b$ with $|a|>|b|$, the $y(x)$ relation tends to give a smaller maximum fractional difference than the $x(y)$ relation.
For example, $\overline{\lambda}_2$ and $\overline{M}_2$ scale as $\sim C^{-5}$ and $\sim C^{-1}$, respectively, and the maximum fractional difference is 0.57\% for the $\overline{M}_2(\overline{\lambda}_2)$ relation, while that of its inverse, $\overline{\lambda}_2(\overline{M}_2)$, is 4.7\%.

To support our numerical results and interpretations, we calculated these quantities analytically in the Newtonian limit adopting the generalized Tolman model. For the
$\overline{M}_{\ell_M}(\overline{\lambda}_{\ell_\lambda})$,
$\overline{S}_{\ell_S}(\overline{\lambda}_{\ell_\lambda})$,
$\overline{M}_{\ell_M}(\overline{\sigma}_{\ell_\sigma})$ and
$\overline{S}_{\ell_S}(\overline{\sigma}_{\ell_\sigma})$
relations, this model reproduces the trends of the fully relativistic calculations performed using the hadronic and quark equations of state.
The $\overline{M}_{\ell_M}(\overline{\lambda}_{\ell_\lambda})$ and $\overline{M}_{\ell_M}(\overline{\sigma}_{\ell_\sigma})$ relations are the most universal in the near-diagonal region, while
the $\overline{S}_{\ell_S}(\overline{\lambda}_{\ell_\lambda})$ relations are not.
The relations for spin multipoles with high orders of $\ell_M$ or $\ell_S$, say $\gtrsim 6$, do not exhibit clear minima of the maximum fractional differences. Consequently, the higher-order spin multipoles $\overline{M}_{\ell_M}$ and $\overline{S}_{\ell_S}$ do not realize the smallest maximum fractional differences in diagonal relations. Whether this applies to fully relativistic numerical calculations is left for future study.

Although relations with smaller maximum fractional differences may appear advantageous for data analysis, this is not always true. 
For example, while the $\overline{M}_2(\overline{M}_4)$ relation yields a smaller maximum fractional difference than $\overline{M}_4(\overline{M}_2)$, it expresses a parameter at a lower post-Newtonian (PN) order ($\overline{M}_2$) in terms of one at a higher PN order ($\overline{M}_4$).
Consequently, when $\overline{M}_2(\overline{M}_4)$ is used, mismodeling of spin multipoles due to equation-of-state variations enters at a lower PN order than when $\overline{M}_4(\overline{M}_2)$ is used, potentially causing larger systematic errors in the inferred parameters~\cite{Yagi2013-kb}.
Determining which relation reduces the parameter-estimation error the most requires a dedicated study such as a Fisher analysis. We leave this to future work.

The relations constructed in this study can be used to express various spin multipoles and tidal deformabilities for a neutron or quark star in terms of a single finite-size parameter such as the leading-order tidal deformability $\lambda_2$. This approach enables us to break degeneracies among different parameters and reduces the statistical uncertainty in the estimation of this single parameter.
Analysis of the correlation among higher-order multipoles will also be useful for studies of binary-black-hole mergers~\cite{Krishnendu2019-dm,Saini2023-jg,Sanger2026-uj}.
In future work, we will
assess systematic errors in parameter estimation induced by the residual equation-of-state dependence of the universal relations
and determine which relations are most useful for gravitational-wave data analysis.
Using a broader range of equations of state, including hybrid equations of state, is expected to make the maximum fractional difference larger by a factor of 2--4~\cite{Carson2019-yk}. We also leave this extension of equations of state for future work.

\section*{Data availability}
\label{sec:data_availability}
The fitting coefficients for all 110 universal relations presented in this work,
for each of the three equation-of-state groups, are openly available in
machine-readable form at
\href{https://doi.org/10.5281/zenodo.22037169}{doi:10.5281/zenodo.22037169}.

\acknowledgements
We thank K. Ioka, T. Damour and T. Tanaka for fruitful discussions and valuable advice.
This work was supported by JST SPRING, Grant Number JPMJSP2110, and the Foundation for Promotion of Astronomy.
The authors thank the Yukawa Institute for Theoretical Physics at Kyoto University, where part of this work was carried out during the Yukawa International Seminar YKIS2026a on ``Black Holes and Neutron Stars with Multi-Messengers''.
K.~K. is supported by JSPS KAKENHI Grant-in-Aid for Scientific Research No.~JP26K07062. K.~Y. acknowledges support from NSF Grants PHY-2309066 and PHY-2339969.
We used Claude Opus 5 to obtain the general solution of~\cref{eq:psi_exterior} and to assist with refining the manuscript text and with code development. All AI-assisted text and code were reviewed and verified by the authors before inclusion.

\appendix
\crefalias{section}{appendix}

\section{Perturbation equations at third and fourth order in spin}
\label{appendix_spin_order34}

Here we present the equations for the spin octupole ($\ell=3$) and hexadecapole ($\ell=4$)~\cite{Benhar2005-vm,Yagi2014-yb,Conde-Ocazionez2025-mg}.
The required variables are:
(1) the $\ell=3$ part of the third-order-in-spin $(t,\phi)$ metric component $\omega_{33}$, i.e.,
the third-order counterpart of $\omega_{11}$,
(2) the $\ell=4$ part of the fourth-order-in-spin perturbation $h_{44}$, i.e.,
the fourth-order counterpart of $h_{22}$ in the $(t,t)$ metric component, and
(3) $v_{44}$, the fourth-order counterpart of $v_{22}$.
At leading order in spin, $S_3$ and
$M_4$ are fixed by $C_{33}^{\mathrm{ext}}$ and $C_{44}^{\mathrm{ext}}$ through
the counterparts of \cref{formula:moments_and_Cext_S1,formula:moments_and_Cext_M2} at third and fourth order
in spin~\cite{Ryan1995-le,Yagi2014-yb},
\begin{align}
S_3 &=  M_*^4 C_{33}^{\mathrm{ext}}+\mathcal{O}(\Omega_*^5), \label{formula:moments_and_Cext_34_S3}\\
M_4 &= \frac{ M_*^5}{735}\Bigl[9432 \left(C_{22}^{\mathrm{ext}}\right)^2
+9428 \chi^2 C_{22}^{\mathrm{ext}}+749 \chi^4 \notag\\*
&\hspace{4.2em}+735 C_{44}^{\mathrm{ext}}-420 \chi C_{33}^{\mathrm{ext}}\Bigr]
+\mathcal{O}(\Omega_*^6), \label{formula:moments_and_Cext_34_M4}
\end{align}
whereas $\omega_{31}$ and $(h_{42},v_{42})$ enter only the
spin corrections to $S_1$ and $M_2$, which we discard.

\subsection{Third order in spin: $\omega_{33}$}
\label{appendix:order3}

The variable $\omega_{33}$ obeys
\begin{equation}
\label{formula:omega33ODE}
\begin{split}
\frac{d^2 \omega_{33}}{d r^2}
+4 \frac{1-\pi r^2(e+P) e^\lambda}{r} \frac{d \omega_{33}}{d r}&\\
-\left[16 \pi(e+P)+\frac{10}{r^{2}}\right] e^\lambda\, \omega_{33} &= S_{\omega 33},
\end{split}
\end{equation}
which differs from \cref{formula:omegaODE} only by the extra $10/r^2$ term and by the
source $S_{\omega 33}$, which is nonlinear in the lower-order variables
$\omega_{11}$, $h_{22}$ and $v_{22}$.
The explicit expression of $S_{\omega 33}$ is given in Eq.~(A30) of Ref.~\cite{Benhar2005-vm}.
The indicial exponents of \cref{formula:omega33ODE} at $r=0$ are $2$ and $-5$, so the
regularity condition is
\begin{equation}
\label{formula:omega33_center}
\omega_{33}(r\to 0)=C_{33}^{\mathrm{int}}\, r^{2}+\mathcal{O}(r^{4}).
\end{equation}

The interior solution and its first derivative are matched to the exterior solution,
\begin{equation}
\label{formula:omega33_ext}
\omega_{33}^{\mathrm{ext}}(r)=C_{33}^{\mathrm{ext}}\, \omega_{33}^{\mathrm{ext},\mathrm{H}}(r)
+\omega_{33}^{\mathrm{ext},\mathrm{P}}(r),
\end{equation}
at $r=R_*$. The homogeneous and particular solutions, $\omega_{33}^{\mathrm{ext},\mathrm{H}}$ and $\omega_{33}^{\mathrm{ext},\mathrm{P}}$ respectively, are given in Eqs.~(A49) and~(A50) of Ref.~\cite{Benhar2005-vm}, whose $(M,J,K,{w}_3)$ correspond to our $(M_*,J_*,C_{22}^{\mathrm{ext}},\omega_{33})$.
\Cref{formula:omega33_ext} and its derivative fix $C_{33}^{\mathrm{ext}}$ and $C_{33}^{\mathrm{int}}$. The latter is needed because
$\omega_{33}$ itself sources the fourth-order equations below.

As in the tidal case (\cref{dens_discont}), care is needed when the energy density is
discontinuous at the surface, because $S_{\omega 33}$ contains $de/dr$ explicitly.
Denoting the coefficient of $de/dr$ in $S_{\omega 33}$ by $F^{\omega_{33}}$ and using $de/dr=-e(R_*-\eta)\,\delta_{\mathrm{D}}(r-R_*)$ with $\eta\to0^+$ and $\delta_{\mathrm{D}}$ being the Dirac delta function, we integrate~\cref{formula:omega33ODE} across the surface and obtain the matching condition
\begin{equation}
\label{formula:omega33_match_disc}
\left.\frac{d\omega_{33}^{\mathrm{int}}}{dr}\right|_{R_*}-e(R_*-\eta)\,F^{\omega_{33}}(R_*)=\left.\frac{d\omega_{33}^{\mathrm{ext}}}{dr}\right|_{R_*}.
\end{equation}
This equation reduces to the ordinary matching condition when the energy density is continuous with $e(R_*)=0$.

\subsection{Fourth order in spin: $h_{44}$ and $v_{44}$}
\label{appendix:order4}

The $\ell=4$, fourth-order variables obey
\begin{align}
\frac{d h_{44}}{d r}
={}& \frac{h_{44}}{\mathfrak{m}\, r(r-2 M)}
\Bigl[2 M^{2}-2 M r\bigl(1+12 \pi r^{2} P+4 \pi r^{2} e\bigr) \notag \\
&\hspace{5.6em}-4 \pi r^{4}\bigl(8 \pi r^{2} P^{2}-P-e\bigr)\Bigr] \notag \\
&-\frac{9 v_{44}}{\mathfrak{m}}+S_{h 44}, \label{formula:h44} \\[1ex]
\frac{d v_{44}}{d r}
={}& -\frac{2 \mathfrak{m}}{r(r-2 M)} h_{44}+S_{v 44}. \label{formula:v44}
\end{align}
Here we define
\begin{equation}
\label{eq:frakm_def}
\mathfrak{m} \coloneq M + 4\pi r^3 P,
\end{equation}
so that $d\nu/dr = 2\mathfrak{m}/[r(r-2M)]$.
The sources $S_{h44}$ and $S_{v44}$ depend only on $M$, $e$, $P$, $\nu$ and on the lower-order
variables $\omega_{11}$, $\omega_{33}$, $h_{22}$ and $v_{22}$.
Their explicit expressions are
given in Eqs.~(A7) and~(A8) of Ref.~\cite{Yagi2014-yb}, respectively, whose
$(R,\rho,p)$ correspond to our $(r,e,P)$.

The regularity conditions at the center are
\begin{align}
h_{44}(r\to 0)&=C_{44}^{\mathrm{int}}\, r^{4}+\mathcal{O}(r^{6}), \label{formula:h44v44_center_h}\\
v_{44}(r\to 0)&=\frac{24}{35} \left(C_{22}^{\mathrm{int}}\right)^{2} r^{4}+\mathcal{O}(r^{6}), \label{formula:h44v44_center_v}
\end{align}
where $C_{22}^{\mathrm{int}}$ is the coefficient in $h_{22}(r\to 0)=C_{22}^{\mathrm{int}} r^2$ introduced in \cref{section:spin_perturbation}.

At $r=R_*$, $h_{44}$ and $v_{44}$ are matched between interior and exterior solutions as
\begin{align}
h_{44}^{\mathrm{ext}}(r)&=C_{44}^{\mathrm{ext}} h_{44}^{\mathrm{ext},\mathrm{H}}(r)+h_{44}^{\mathrm{ext},\mathrm{P}}(r), \label{formula:h44v44_ext_h}\\
v_{44}^{\mathrm{ext}}(r)&=C_{44}^{\mathrm{ext}} v_{44}^{\mathrm{ext},\mathrm{H}}(r)+v_{44}^{\mathrm{ext},\mathrm{P}}(r). \label{formula:h44v44_ext_v}
\end{align}
The homogeneous solutions $h_{44}^{\mathrm{ext},\mathrm{H}}$,
$v_{44}^{\mathrm{ext},\mathrm{H}}$ and the particular solutions
$h_{44}^{\mathrm{ext},\mathrm{P}}$, $v_{44}^{\mathrm{ext},\mathrm{P}}$
are given in Eqs.~(C5)--(C8) of Ref.~\cite{Yagi2014-yb}, whose $(R,J)$ correspond to our $(r,J_*)$. The two conditions in \cref{formula:h44v44_ext_h,formula:h44v44_ext_v} then
determine $C_{44}^{\mathrm{ext}}$, from which $M_4$ follows through
\cref{formula:moments_and_Cext_34_M4}.

As in~\cref{formula:omega33_match_disc}, the matching conditions for discontinuous energy density at the surface are
\begin{align}
h_{44}^{\mathrm{int}}(R_*)-e(R_*-\eta) F^{ h_{44}}(R_*)&=h_{44}^{\mathrm{ext}}(R_*) , \label{formula:h44v44_match_disc_h}\\
v_{44}^{\mathrm{int}}(R_*)-e(R_*-\eta) F^{ v_{44}}(R_*)&=v_{44}^{\mathrm{ext}}(R_*). \label{formula:h44v44_match_disc_v}
\end{align}

\section{Formulas for magnetic-type tidal deformation}
\label{appendix_tidal_mags}

The exterior solutions for the magnetic-type tidal deformation are given by $\psi_\ell(\hat r)=b_{P\ell} \psi_{P\ell}(\hat r)+b_{Q\ell} \psi_{Q\ell}(\hat r)$,
where $\psi_\ell$ is the master function, $\psi_{P\ell}$ and $\psi_{Q\ell}$ are the growing and decaying solutions, respectively, and $b_{P\ell}$ and $b_{Q\ell}$ are constants. This master function defines $y^{\text{(m)}}_\ell = d \ln \psi_\ell / d\ln \hat r$ used in \cref{section:tidalell}. The differential equation for this function in the exterior vacuum spacetime is given in Refs.~\cite{Cunningham1978-tr,Damour2009-ic} as
\begin{widetext}
\begin{equation}
\label{eq:psi_exterior}
\psi_\ell''+\frac{2}{\hat{r}^{2}}\left(1-\frac{2}{\hat{r}}\right)^{-1}\psi_\ell'
-\left(1-\frac{2}{\hat{r}}\right)^{-1}
\left[\frac{\ell(\ell+1)}{\hat{r}^{2}}-\frac{6}{\hat{r}^{3}}\right]\psi_\ell=0.
\end{equation}
Using the Frobenius method,%
\footnote{%
 For $\psi_{Q\ell}$, the expansions around $\hat{r}=0$ and $\hat{r}=2$ do not converge as $\hat{r}\to\infty$,
 and therefore the expansion around $\hat{r}=\infty$ is needed.
 In contrast, the expansions around $\hat{r}=0$, $2$, and $\infty$ all terminate for
 $\psi_{P\ell}$ as $\hat r \to \infty$ and yield the same polynomial up to normalization, although written in
 different forms. We quote the simplest one, obtained from the expansion around $\hat{r}=0$,
 in~\cref{formula:general_psiPell_psiQell_appendB}.
}
we obtain the general forms of $\psi_{P\ell}$ and $\psi_{Q\ell}$ for arbitrary integer $\ell \geq 2$ as
\begin{equation}
\label{formula:general_psiPell_psiQell_appendB}
\psi_{P\ell} \propto \hat{r}^{3}\,{}_2F_1\!\left(2-\ell,\,3+\ell;\,5;\,\frac{\hat{r}}{2}\right),
\qquad
\psi_{Q\ell} \propto \hat{r}^{-\ell}\,{}_2F_1\!\left(\ell-1,\,\ell+3;\,2\ell+2;\,\frac{2}{\hat{r}}\right).
\end{equation}
The hypergeometric function in $\psi_{P\ell}$ terminates as a polynomial of degree $\ell-2$,
whereas that in $\psi_{Q\ell}$ is an infinite series, which converges because $2/\hat{r}<1$
outside the star.

Explicit forms of the exterior solutions for $\ell=2,3$ and $4$ are given by (the expressions for $\ell=2$ agree with those presented in Ref.~\cite{Damour2009-ic})
\begin{align}
\psi_{P2}&=\hat{r}^3, \label{eq:psi_PQ_sol_234_P2}\\
\psi_{Q2}&=-\frac{5}{96} \hat{r}^3 \left[2 \left(\frac{6}{\hat{r}^4}+\frac{4}{\hat{r}^3}+\frac{3}{\hat{r}^2}+\frac{3}{\hat{r}}\right)+3 \log \left(1-\frac{2}{\hat{r}}\right)\right], \label{eq:psi_PQ_sol_234_Q2}\\
\psi_{P3}&=\frac{1}{3} \left(3-\frac{5}{\hat{r}}\right) \hat{r}^4, \label{eq:psi_PQ_sol_234_P3}\\
\psi_{Q3}&=\frac{7}{160} \hat{r}^4 \left[2 \left(\frac{6}{\hat{r}^5}+\frac{10}{\hat{r}^4}+\frac{15}{\hat{r}^3}+\frac{30}{\hat{r}^2}-\frac{45}{\hat{r}}\right)+15 \left(\frac{5}{\hat{r}}-3\right) \log
   \left(1-\frac{2}{\hat{r}}\right)\right], \label{eq:psi_PQ_sol_234_Q3}\\
\psi_{P4}&=\frac{1}{7} \left(\frac{15}{\hat{r}^2}-\frac{21}{\hat{r}}+7\right) \hat{r}^5, \label{eq:psi_PQ_sol_234_P4}\\
\psi_{Q4}&=-\frac{21}{160} \hat{r}^5 \left[15 \left(\frac{15}{\hat{r}^2}-\frac{21}{\hat{r}}+7\right) \log \left(1-\frac{2}{\hat{r}}\right)+2 \left(\frac{2}{\hat{r}^6}+\frac{6}{\hat{r}^5}+\frac{15}{\hat{r}^4}+\frac{50}{\hat{r}^3}-\frac{210}{\hat{r}^2}+\frac{105}{\hat{r}}\right)\right]. \label{eq:psi_PQ_sol_234_Q4}
\end{align}
The explicit forms above are normalized so that $\psi_{P\ell} \simeq \hat{r}^{\ell+1}$ and $\psi_{Q\ell} \simeq \hat{r}^{-\ell}$ as $\hat{r} \to \infty$.

Explicit formulas for the magnetic-type tidal deformabilities $\sigma_\ell$ are, using $y^{\text{(m)}}_{\ell*} \coloneq y^{\text{(m)}}_\ell(R_*)$,
\begin{align}
\sigma_2 ={}& \frac{2 M_*^5}{5}\, (2 C-1)(y^\text{(m)}_{2*}-3) \notag\\*
&\times\Bigl[ 24 (y^\text{(m)}_{2*}+1) C^5+4 (y^\text{(m)}_{2*}-3) C^4+4 (y^\text{(m)}_{2*}-3) C^3+6 (y^\text{(m)}_{2*}-3) C^2-6 (y^\text{(m)}_{2*}-3) C \notag\\*
&\hphantom{{}\times\Bigl[}+3 (y^\text{(m)}_{2*}-3)(2 C-1) \log (1-2 C) \Bigr]^{-1} ,\\[6pt]
\sigma_3 ={}& \frac{16 M_*^7}{315}\, (2 C-1) \bigl(5 (y^\text{(m)}_{3*}-3) C-3 (y^\text{(m)}_{3*}-4)\bigr) \notag\\*
&\times\Bigl[ 24 (y^\text{(m)}_{3*}+1) C^6+4 (7 y^\text{(m)}_{3*}-3) C^5+20 (2 y^\text{(m)}_{3*}-3) C^4+30 (3 y^\text{(m)}_{3*}-7) C^3 \notag\\*
&\hphantom{{}\times\Bigl[}-30 (8 y^\text{(m)}_{3*}-27) C^2+90 (y^\text{(m)}_{3*}-4) C \notag\\*
&\hphantom{{}\times\Bigl[}+\bigl(150 (y^\text{(m)}_{3*}-3) C^2-15 (11 y^\text{(m)}_{3*}-39) C+45 (y^\text{(m)}_{3*}-4)\bigr) \log (1-2 C) \Bigr]^{-1}, \\[6pt]
\sigma_4 ={}& \frac{4 M_*^9}{3087}\, (2 C-1) \bigl(15 (y^\text{(m)}_{4*}-3) C^2-21 (y^\text{(m)}_{4*}-4) C+7 (y^\text{(m)}_{4*}-5)\bigr) \notag\\*
&\times\Bigl[ 8 (y^\text{(m)}_{4*}+1) C^7+4 (5 y^\text{(m)}_{4*}-1) C^6+12 (4 y^\text{(m)}_{4*}-5) C^5+10 (17 y^\text{(m)}_{4*}-37) C^4 \notag\\*
&\hphantom{{}\times\Bigl[}-10 (94 y^\text{(m)}_{4*}-317) C^3+210 (4 y^\text{(m)}_{4*}-17) C^2-210 (y^\text{(m)}_{4*}-5) C \notag\\*
&\hphantom{{}\times\Bigl[}+\bigl(450 (y^\text{(m)}_{4*}-3) C^3-45 (19 y^\text{(m)}_{4*}-71) C^2+105 (5 y^\text{(m)}_{4*}-22) C-105 (y^\text{(m)}_{4*}-5)\bigr) \log (1-2 C) \Bigr]^{-1}.
\end{align}
\end{widetext}

\section{Universal relations using different groups of equations of state}
\label{section:Other_UR_among_various_params}

\begin{figure*}[t]
\centering
\includegraphics[width=\linewidth]{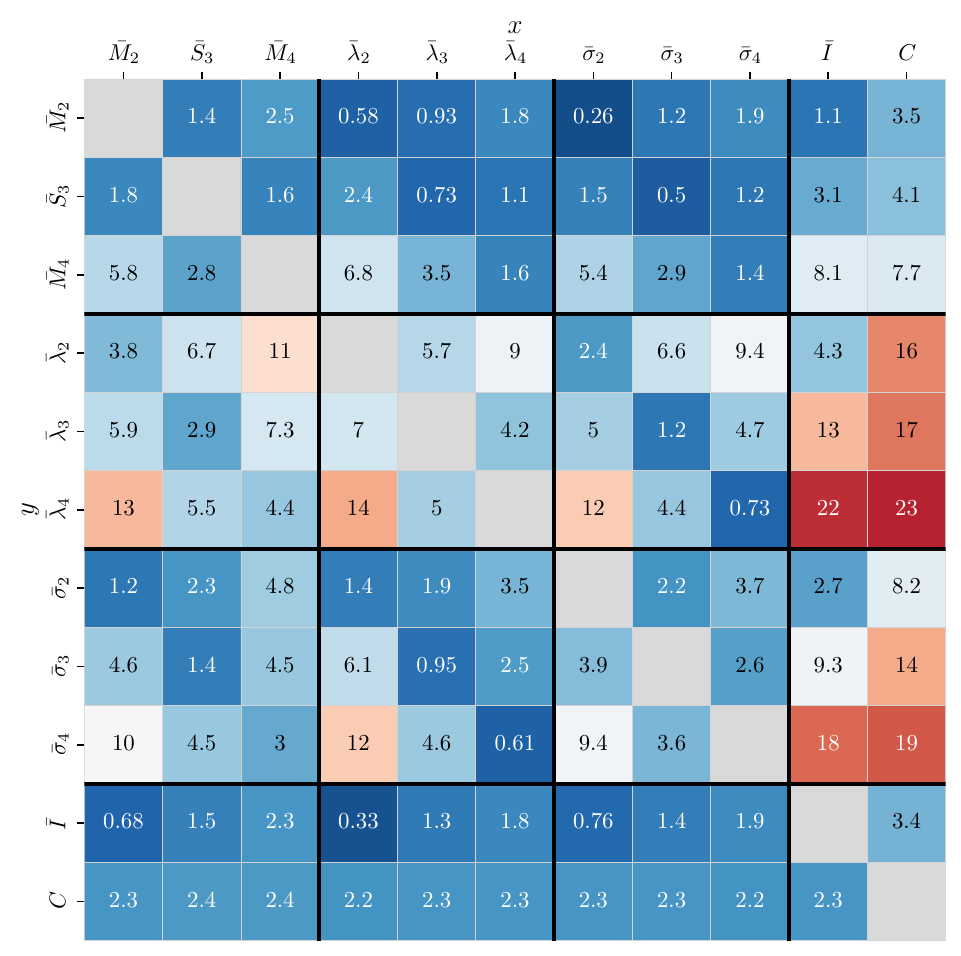}
\leftalignshortcaption
\caption{Same as \cref{tab:universal_relation_errors_color_without_poly}, but only for the hadronic equations of state.}
\label{tab:universal_relation_errors_color_NS}
\end{figure*}

\begin{figure*}[t]
\centering
\includegraphics[width=\linewidth]{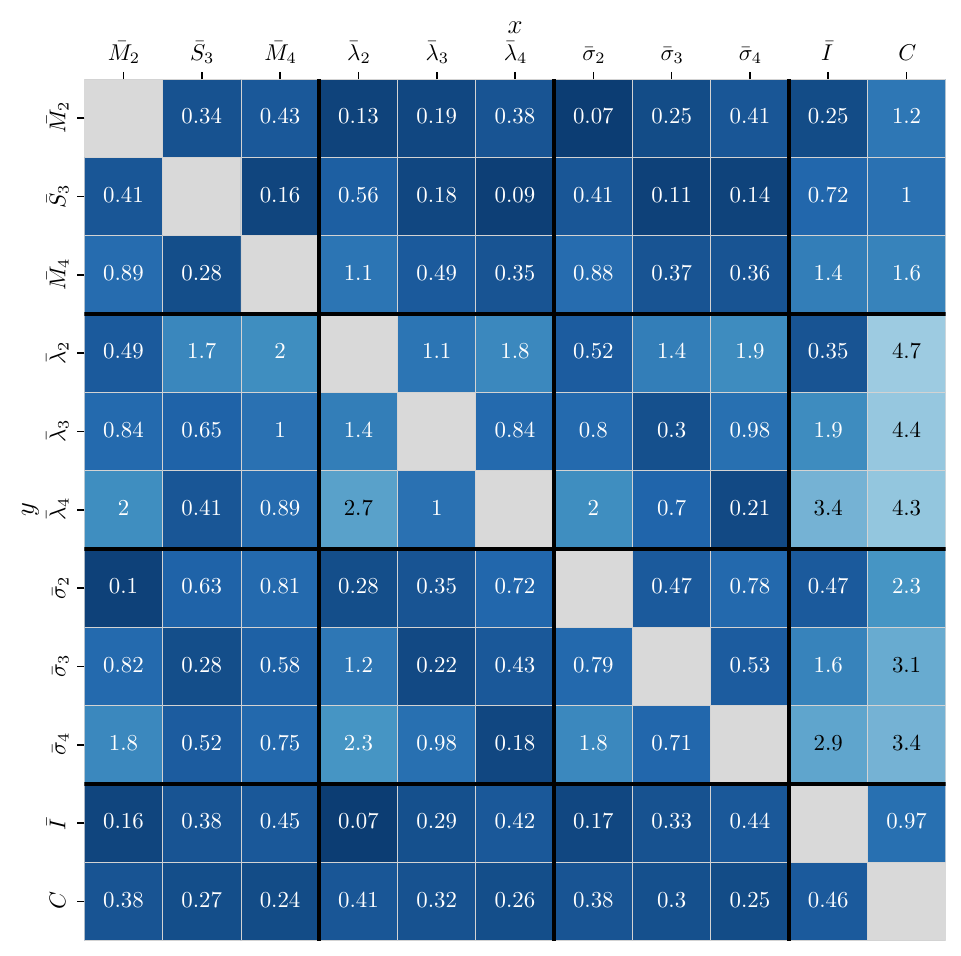}
\leftalignshortcaption
\caption{Same as \cref{tab:universal_relation_errors_color_without_poly}, but only for the quark equations of state.
}
\label{tab:universal_relation_errors_color_QS}
\end{figure*}

In \cref{tab:universal_relation_errors_color_NS,tab:universal_relation_errors_color_QS}, we show the maximum fractional difference of universal relations for the hadronic and quark equation-of-state groups, respectively.
In \cref{sec:UR_various_params}, and for the generalized Tolman model in \cref{sec:results_and_discussions_II}, we have seen that the $\overline{M}_{\ell_M}(\overline{\lambda}_{\ell_\lambda})$ and $\overline{M}_{\ell_M}(\overline{\sigma}_{\ell_\sigma})$ relations are most accurate for the diagonal pairs $\ell_M=\ell_\lambda$. In contrast, the $\overline{S}_{\ell_S}(\overline{\lambda}_{\ell_\lambda})$ relations become more accurate as $\ell_\lambda$ increases when both hadronic and quark equations of state are included.
However, when only hadronic equations of state are considered, $\overline{S}_3(\overline{\lambda}_3)$ is more accurate than $\overline{S}_3(\overline{\lambda}_4)$, contrary to the analytic prediction of the generalized Tolman model. This may imply that the density discontinuity at the surface changes the trend of universality in a subtle manner.

\section{Effect of the black-hole limit on the fractional differences of $y(x)$ and $x(y)$}
\label{sec:bh_limit_explanation}

\begin{figure*}[tbp]
\centering
\includegraphics[width=0.97\linewidth]{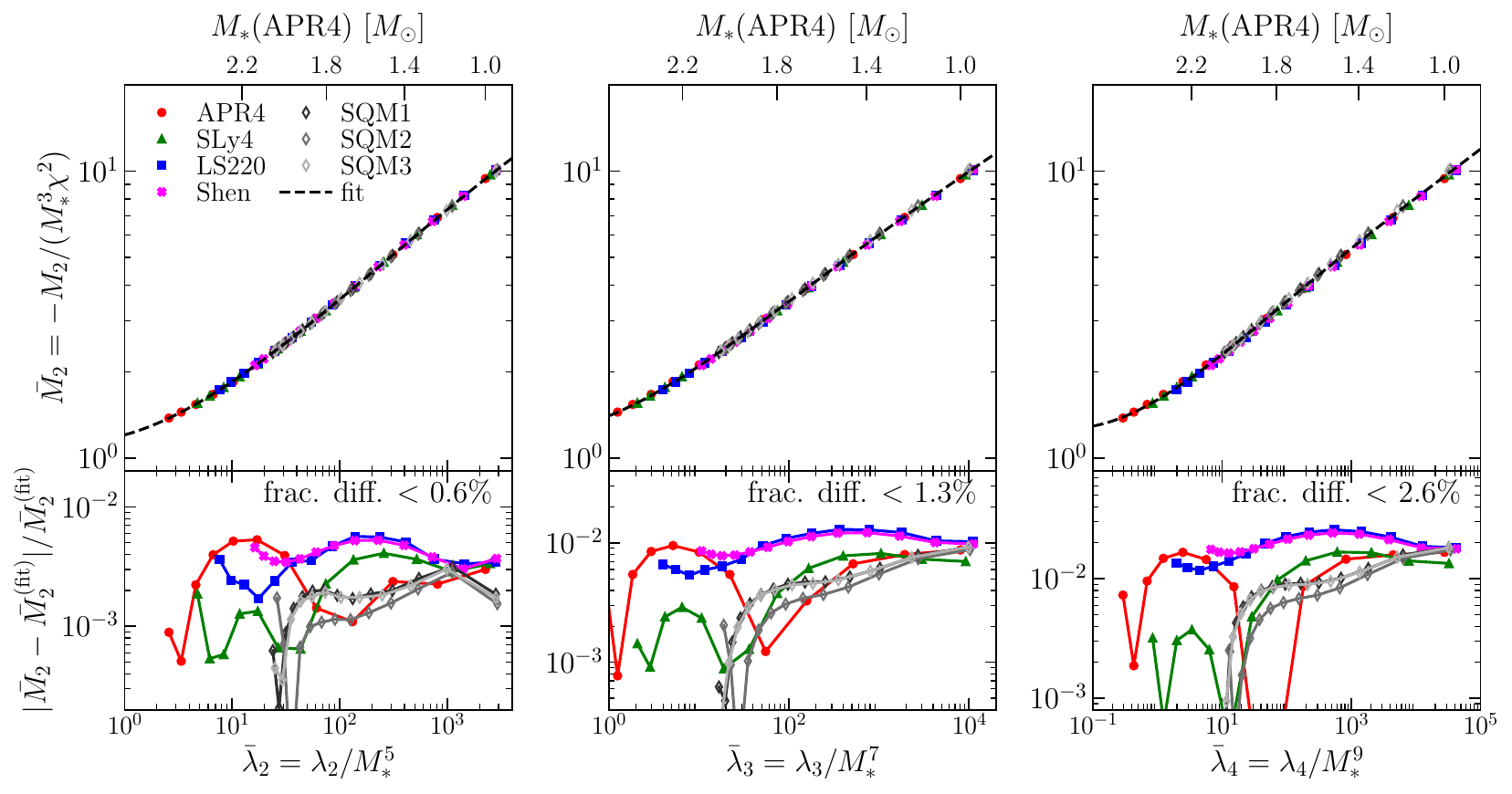}
\caption{Same as \cref{fig:S3_lam_relation}, but for $\overline{M}_2(\overline{\lambda}_{\ell_\lambda})$ relations. The left panel is also presented in \cref{fig:M2lam2_lam2M2_relation} and is reproduced here for completeness.}
\label{fig:M2_lam_relation}
\vspace{1.5\baselineskip}
\includegraphics[width=0.97\linewidth]{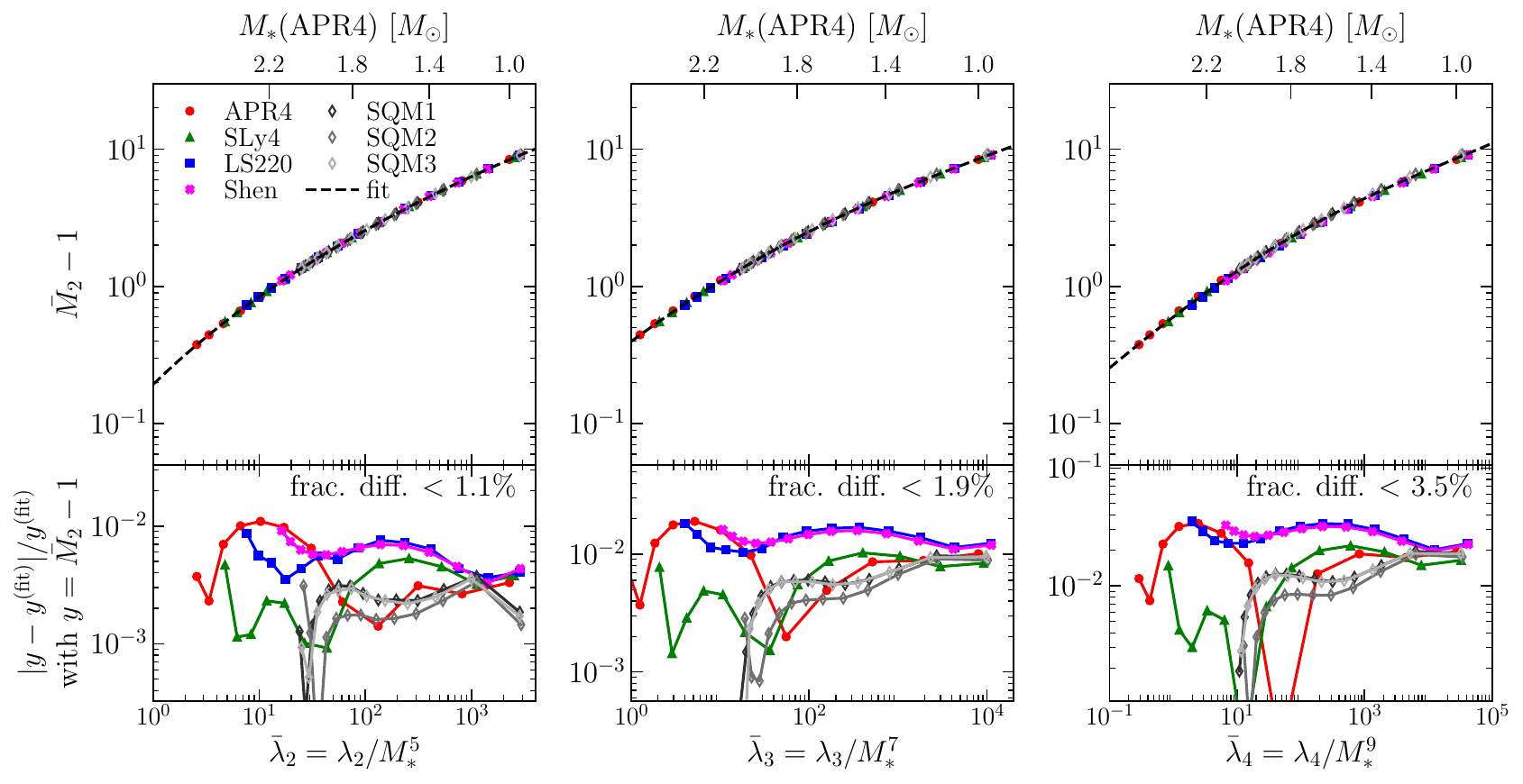}
\caption{Same as \cref{fig:S3_lam_relation}, but for the $(\overline{M}_2 - 1)(\overline{\lambda}_{\ell_\lambda})$ relations.
The value at the black-hole limit, 1, is subtracted in order to make both parameters on the axes approach 0.
The maximum fractional differences increase by a factor of 1.4--1.8 compared to those presented in \cref{fig:M2_lam_relation}.}
\label{fig:M2m1_lam234_relation}
\end{figure*}

Another possible explanation for the discrepancy between the fractional differences of the $y(x)$ and $x(y)$ relations discussed in \cref{Partial_Explanation_by_order_of_C} is that the denominator $y^\text{(fit)}$ in the fractional difference expression may approach zero in the black-hole limit, amplifying $\vert{}y-y^\text{(fit)}\vert{}/y^\text{(fit)}$.
Specifically, while spin multipoles become unity at the black-hole limit, tidal deformabilities vanish. Thus, for example, $|\overline{\lambda}_2-\overline{\lambda}_2^\text{(fit)}|/\overline{\lambda}_2^\text{(fit)}$ becomes large at this limit because of the vanishing denominator, while $|\overline{M}_2-\overline{M}_2^\text{(fit)}|/\overline{M}_2^\text{(fit)}$ remains small.
To investigate this effect, let us force the quadrupole moment parameter to go to zero in the black-hole limit by studying $\overline{M}_2 - 1$ against $\overline{\lambda}_{\ell_\lambda}$. The $\overline{M}_2 (\overline{\lambda}_{\ell_\lambda})$ and $(\overline{M}_2 - 1) (\overline{\lambda}_{\ell_\lambda})$ relations are shown in \cref{fig:M2_lam_relation,fig:M2m1_lam234_relation}, respectively.
   We see that the subtraction of the black-hole limit increases the maximum fractional difference by a factor of $1.4$--$1.8$ compared to the original $\overline{M}_2(\overline{\lambda}_{\ell_\lambda})$ relations. Moreover, the maximum errors occur near the black-hole limit after the subtraction of limiting values.
   Although the increase is consistent with the expectation, because the change is less than a factor of 2, the small-denominator effect at the black-hole limit accounts for only a part of the difference between a relation and its inverse.
We have also checked that the same holds for the $(\overline{S}_3 - 1)(\overline{\lambda}_{\ell_\lambda})$ relations,
for which the maximum fractional difference increases by a factor of 1.0--1.5 compared to the $\overline{S}_3(\overline{\lambda}_{\ell_\lambda})$ relations.

\section{Supplemental analytic formulas for the generalized Tolman model}
\label{section:Other_analytical_formulas_for_parameters}

In this appendix, we present various analytic expressions within the generalized Tolman model.
By integrating \cref{eq:M_P_ODE_Newton_M,eq:M_P_ODE_Newton_P} under the generalized Tolman model given by \cref{formula:generalized_Tolman_model}, we obtain the mass $M(r)$ enclosed within radius $r$ and the pressure profile $P(r)$ in the Newtonian limit as
\begin{widetext}
\begin{align}
  M(r)&=-\frac{4 \pi  \rho_c \left(3 \delta  r^5-5 r^3 R_*^2\right)}{15 R_*^2} \notag\\*
  &=\frac{M_* \left(3 \delta  r^5-5 r^3 R_*^2\right)}{(3 \delta -5) R_*^5} \label{eq:M_P_Newton_GTolman_solution_M}\\
  P(r)&=P_c-\frac{2 \pi  \rho_c^2 r^2 \left(\delta ^2 r^4-4 \delta  r^2 R_*^2+5 R_*^4\right)}{15 R_*^4} \notag\\*
  &=\frac{2 \pi  \rho_c^2 \left(-\delta ^2 r^6+4 \delta  r^4 R_*^2-5 r^2 R_*^4+\left(\delta ^2-4 \delta +5\right)
   R_*^6\right)}{15 R_*^4} \notag\\*
  &=\frac{15 M_*^2 \left(-\delta ^2 r^6+4 \delta  r^4 R_*^2-5 r^2 R_*^4+\left(\delta ^2-4 \delta +5\right) R_*^6\right)}{8 \pi  (3
   \delta -5)^2 R_*^{10}}. \label{eq:M_P_Newton_GTolman_solution_P}
\end{align}
\end{widetext}
We used the boundary condition $M(R_*)=M_*$ to eliminate the central density $\rho_c$ and
$P(R_*)=0$ to eliminate the central pressure $P_c$.

Substituting \cref{formula:generalized_Tolman_model} into \cref{formula:moment_isodens_formula_M,formula:moment_isodens_formula_S}, we obtain the spin multipoles below. We also provide expressions for the radial integral $\mathcal R_\ell$ in Eq.~\eqref{formula:RintegIinteg_R} and the angular velocity $\Omega_*$ in Eq.~\eqref{formula:RintegIinteg_Omega} for completeness. The first line of each formula is exact for arbitrary $\varepsilon$ under the ellipsoidal isodensity approximation, and the second line gives its leading-order form in the slow-rotation approximation $\varepsilon \ll 1$:
\begin{widetext}
\begin{align}
  \mathcal{R}_\ell&=\frac{15 M_* (3 \delta +(\delta -1) \ell-5) R_*^\ell}{4 \pi  (3 \delta -5) (\ell+3) (\ell+5)} \left(1-\varepsilon^2\right)^{-(\ell+3)/6} \notag\\*
  &=\frac{15 M_* (3 \delta +(\delta -1) \ell-5) R_*^\ell}{4 \pi  (3 \delta -5) (\ell+3) (\ell+5)}+\mathcal{O}(\varepsilon^{2}) \label{eq:spin_moments_GTolman_R}\\
  \Omega_* &=  \left[\frac{5 \left(7 \delta ^2-24 \delta +21\right) \sqrt{1-\varepsilon^2} M_*}{2 (5-3 \delta ) (7-5 \delta) \varepsilon^3 R_*^3} \left(\left(3-2 \varepsilon^2\right) \arcsin(\varepsilon)-3 \sqrt{1-\varepsilon^2} \varepsilon\right)\right]^{1/2}  \notag\\*
  &= \sqrt{\frac{2}{3}} \varepsilon \sqrt{\frac{\left(7 \delta ^2-24 \delta +21\right) M_*}{\left(15 \delta ^2-46 \delta +35\right) R_*^3}}+\mathcal{O}(\varepsilon^3) \label{eq:spin_moments_GTolman_Omega}\\
  M_\ell&=\frac{15 M_* (3 \delta +(\delta -1) \ell-5) (-1)^{\ell/2} (\varepsilon R_*)^\ell}{(3 \delta -5) (\ell+1) (\ell+3) (\ell+5)} \left(1-\varepsilon^2\right)^{-\ell/6} \notag\\*
  &=\frac{15 M_* (3 \delta +(\delta -1) \ell-5) (-1)^{\ell/2} (\varepsilon R_*)^\ell}{(3 \delta -5) (\ell+1) (\ell+3) (\ell+5)}+\mathcal{O}(\varepsilon^{\ell+2}) \label{eq:spin_moments_GTolman_M}\\
  S_\ell&=\frac{30 (4 \delta +(\delta -1) \ell-6)}{(3 \delta -5) (\ell+2) (\ell+4) (\ell+6)}\, M_* \Omega_* (-1)^{(\ell-1)/2} \varepsilon^{\ell-1} R_*^{\ell+1} \left(1-\varepsilon^2\right)^{-(\ell+1)/6} \notag\\*
  &=\frac{30 (4 \delta +(\delta -1) \ell-6)}{(3 \delta -5) (\ell+2) (\ell+4) (\ell+6)} \sqrt{\frac{2}{3}} \sqrt{\frac{7 \delta ^2-24 \delta +21}{15 \delta ^2-46 \delta +35}}\, M_*^{3/2} R_*^{\ell-1/2} (-1)^{(\ell-1)/2} \varepsilon^{\ell}+\mathcal{O}(\varepsilon^{\ell+2}) \label{eq:spin_moments_GTolman_S}\\
  \chi&=\frac{S_1}{M_*^2}=\frac{2 (5 \delta -7)}{7 (3 \delta -5)} \frac{\Omega_* R_*^2}{M_*} \left(1-\varepsilon^2\right)^{-1/3} \notag\\*
  &=\frac{2 (5 \delta -7) \varepsilon}{7 (3 \delta -5)} C^{-1/2} \sqrt{\frac{14 \delta ^2-48 \delta +42}{45 \delta ^2-138 \delta +105}}+\mathcal{O}(\varepsilon^3). \label{eq:spin_moments_GTolman_chi}
\end{align}
\end{widetext}

\section{Relations among spin multipoles and among tidal deformabilities for the generalized Tolman model}
\label{section:Other_analytic_relations}

\begin{figure*}[tp]
\centering
\includegraphics[width=\textwidth]{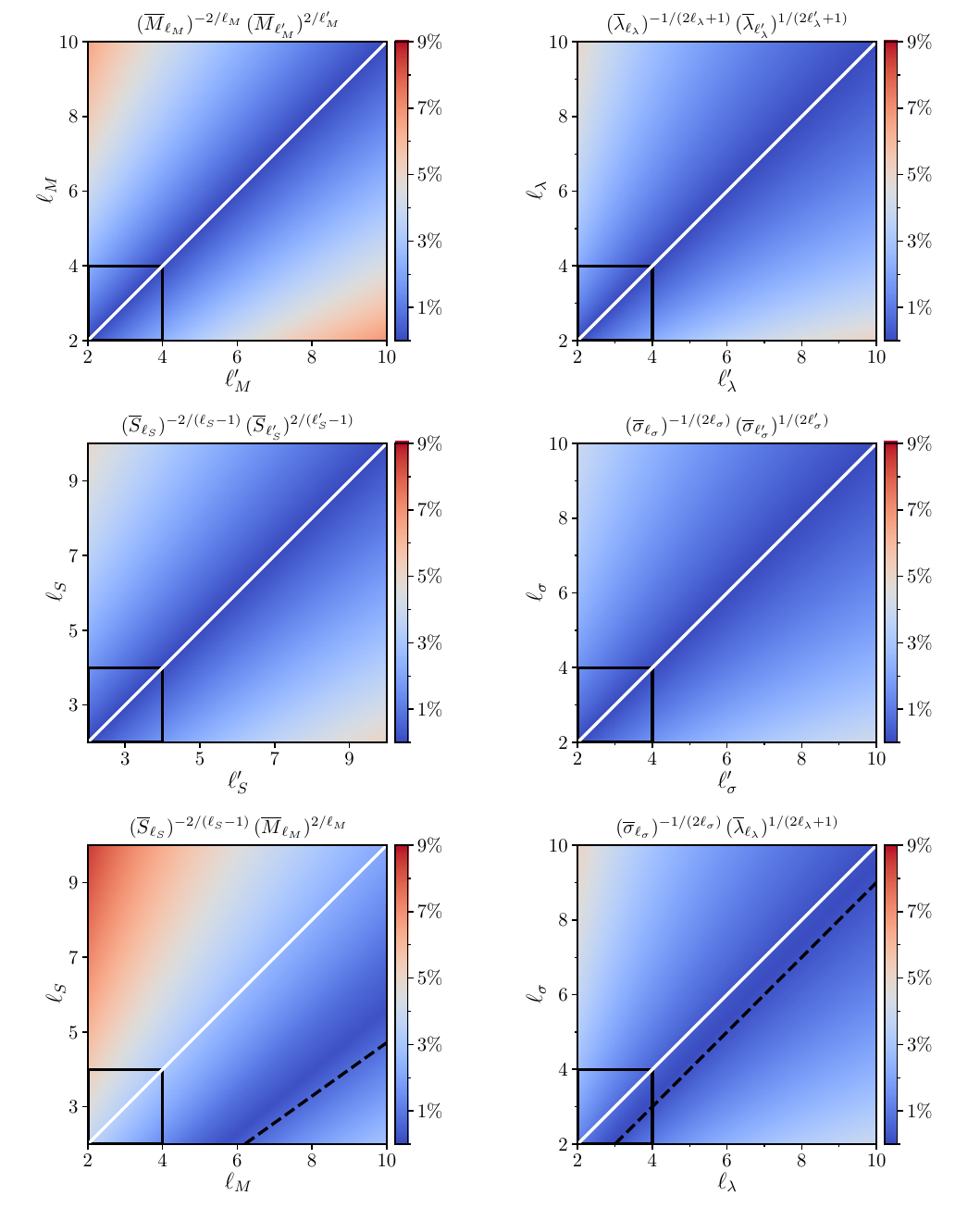}
\caption{Same as \cref{fig:Mllaml_analytic_relation_combined}, but for the $\overline{M}_{\ell_M}(\overline{M}_{\ell'_M})$ (top left), $\overline{S}_{\ell_S}(\overline{S}_{\ell'_S})$ (middle left), $\overline{S}_{\ell_S}(\overline{M}_{\ell_M})$ (bottom left), $\overline{\lambda}_{\ell_\lambda}(\overline{\lambda}_{\ell'_\lambda})$ (top right), $\overline{\sigma}_{\ell_\sigma}(\overline{\sigma}_{\ell'_\sigma})$ (middle right), and $\overline{\sigma}_{\ell_\sigma}(\overline{\lambda}_{\ell_\lambda})$ (bottom right) relations.}
\label{fig:other_analytic_relation_combined}
\end{figure*}

\Cref{fig:other_analytic_relation_combined} shows the maximum fractional difference in \cref{formula:fractional_difference_definition_analytic_relation} for relations among spin multipoles and among tidal deformabilities, with $R_{M\lambda}$ replaced by the combination shown above each panel.
For the relations between two parameters within the same class (the top and middle rows of \cref{fig:other_analytic_relation_combined}), with orders distinguished by the prime, the equation-of-state insensitivity at first order in $\delta$ holds only for the diagonal case, and thus no black dashed line is drawn.

In the left column of \cref{fig:other_analytic_relation_combined},
we show the maximum fractional difference of relations among spin multipole moments.
For the $\overline{M}_{\ell_M}(\overline{M}_{\ell'_M})$ and $\overline{S}_{\ell_S}(\overline{S}_{\ell'_S})$ relations,
the maximum fractional difference increases with the distance from the diagonal line,
consistent with the diagonal trend found in the numerical results in~\cref{sec:UR_various_params}.
For the $\overline{S}_{\ell_S}(\overline{M}_{\ell_M})$ relation, the most universal region lies off the diagonal.
The expression without the Taylor expansion predicts the minimum at $\ell_S \sim \ell_M-5$. We have checked that this trend can be recovered using a polytropic equation of state as done in Ref.~\cite{Stein2013-rk}.

In the right column of \cref{fig:other_analytic_relation_combined},
we show the maximum fractional difference of relations among tidal deformabilities.
For the $\overline{\lambda}_{\ell_\lambda}(\overline{\lambda}_{\ell'_\lambda})$ and $\overline{\sigma}_{\ell_\sigma}(\overline{\sigma}_{\ell'_\sigma})$ relations, the maximum fractional difference also increases with the distance from the diagonal, and the latter relations have slightly smaller values than the former, both in overall agreement with the numerical result.
Among the four relations within the same class, the $\overline{M}_{\ell_M}(\overline{M}_{\ell'_M})$ relations have the largest errors, especially at large $\ell$.
Finally, for the $\overline{\sigma}_{\ell_\sigma}(\overline{\lambda}_{\ell_\lambda})$ relation, the most universal region lies slightly off the diagonal, following $\ell_\sigma \sim \ell_\lambda-1$, in agreement with the numerical result for $\overline{\sigma}_2 (\overline{\lambda}_{\ell_\lambda})$.
However, unlike the numerical result, the analytic maximum fractional difference is small over a wide range of $(\ell_\sigma,\ell_\lambda)$.

Expanding $R_{M\lambda}$, $R_{S\lambda}$, $R_{M\sigma}$, and $R_{S\sigma}$ in \cref{formula:analytical_relations_not_explicit_RMlam,formula:analytical_relations_not_explicit_RSlam,formula:analytical_relations_not_explicit_RMsig,formula:analytical_relations_not_explicit_RSsig} around $\delta=0$, we obtain the first-order coefficients as
\begin{align}
d_{M\lambda} &{}= -\frac{4[(\ell_M-9)(\ell_\lambda+5)+49]}{35(\ell_M+5)(2\ell_\lambda+3)}, \label{eq:d1_coefficients_GTolman_Mlam}\\
d_{S\lambda} &{}= -\frac{4[(\ell_S-4)(\ell_\lambda+5)+35]}{35(\ell_S+6)(2\ell_\lambda+3)}, \label{eq:d1_coefficients_GTolman_Slam}\\
d_{M\sigma} &{}= -\frac{4[(\ell_M-9)(\ell_\sigma+6)+49]}{35(\ell_M+5)(2\ell_\sigma+5)}, \label{eq:d1_coefficients_GTolman_Msig}\\
d_{S\sigma} &{}= -\frac{4[(\ell_S-4)(\ell_\sigma+6)+35]}{35(\ell_S+6)(2\ell_\sigma+5)}. \label{eq:d1_coefficients_GTolman_Ssig}
\end{align}
Setting these coefficients to zero gives \cref{eq:d1Mlam_zero_condition,eq:d1Msig_zero_condition,eq:d1Slam_zero_condition,eq:d1Ssig_zero_condition}.
For the $\overline{S}_{\ell_S}(\overline{M}_{\ell_M})$ and $\overline{\sigma}_{\ell_\sigma}(\overline{\lambda}_{\ell_\lambda})$ relations, we expand $(\overline{S}_{\ell_S})^{-2/(\ell_S-1)}(\overline{M}_{\ell_M})^{2/\ell_M}$ and $(\overline{\sigma}_{\ell_\sigma})^{-1/(2\ell_\sigma)}(\overline{\lambda}_{\ell_\lambda})^{1/(2\ell_\lambda+1)}$ in the same way and denote the first-order coefficients by $d_{SM}$ and $d_{\sigma\lambda}$, respectively:
\begin{align}
d_{SM} &{}= \frac{4(5\ell_M-7\ell_S-17)}{35(\ell_M+5)(\ell_S+6)}, \label{eq:d1_coefficients_GTolman_SM}\\
d_{\sigma\lambda} &{}= \frac{4(\ell_\lambda-\ell_\sigma-1)}{5(2\ell_\lambda+3)(2\ell_\sigma+5)}. \label{eq:d1_coefficients_GTolman_siglam}
\end{align}

\clearpage

\bibliography{local_refs,refs_paperpile_sanitized}
\end{document}

%% file: tables/fit_coefficients_combined_maintext.tex
\begin{table*}[htbp]
\caption{Fitting coefficients of \cref{eq:fitting_function}, $\ln y_i = a_i + b_i\ln x_i + c_i(\ln x_i)^2 + d_i(\ln x_i)^3 + e_i(\ln x_i)^4$, for three groups of equations of state:
NS (APR4, SLy4, LS220, Shen),
QS (SQM1, SQM2, SQM3) and
NS \& QS, i.e., all the seven
equations of state.
Only the relations that appear in the main text are listed.
The maximum fractional differences (\%) are shown in the last column.
Fitting functions differ between NS and QS, and thus we may adopt relations with small maximum fractional differences if the observed stars are identified as neutron stars or quark stars.}
\label{table:maintext_fitting_coeffs}
\renewcommand{\arraystretch}{1.1}
\begin{NiceTabular}[color-inside]{ccccccccc}
\hline\hline
$y_i$ & $x_i$ & group & $a_i$ & $b_i$ & $c_i$ & $d_i$ & $e_i$ & max. frac. diff. (\%) \\
\hline
$\overline{S}_3$ & $\overline{\lambda}_2$ & NS & $0.3214$ & $0.2527$ & $0.0391$ & $-5.08\times 10^{-3}$ & $2.04\times 10^{-4}$ & 2.4 \\
 &  & QS & $0.6045$ & $0.0808$ & $0.0740$ & $-8.28\times 10^{-3}$ & $3.11\times 10^{-4}$ & 0.6 \\
 &  & NS \& QS & $0.2718$ & $0.3216$ & $0.0105$ & $-8.71\times 10^{-4}$ & $-5.51\times 10^{-6}$ & 3.5 \\
\hline
\rowcolor{gray!15}$\overline{S}_3$ & $\overline{\lambda}_3$ & NS & $0.6195$ & $0.2378$ & $0.0165$ & $-2.35\times 10^{-3}$ & $9.30\times 10^{-5}$ & 0.7 \\
\rowcolor{gray!15} &  & QS & $0.6174$ & $0.2506$ & $0.0101$ & $-1.45\times 10^{-3}$ & $5.14\times 10^{-5}$ & 0.2 \\
\rowcolor{gray!15} &  & NS \& QS & $0.6175$ & $0.2437$ & $0.0137$ & $-2.00\times 10^{-3}$ & $7.97\times 10^{-5}$ & 1.7 \\
\hline
$\overline{S}_3$ & $\overline{\lambda}_4$ & NS & $0.8421$ & $0.2075$ & $7.57\times 10^{-3}$ & $-1.16\times 10^{-3}$ & $4.37\times 10^{-5}$ & 1.1 \\
 &  & QS & $0.8135$ & $0.2377$ & $-7.49\times 10^{-4}$ & $-2.72\times 10^{-4}$ & $9.76\times 10^{-6}$ & 0.1 \\
 &  & NS \& QS & $0.8421$ & $0.2096$ & $7.76\times 10^{-3}$ & $-1.30\times 10^{-3}$ & $5.27\times 10^{-5}$ & 1.3 \\
\hline
\rowcolor{gray!15}$\overline{M}_2$ & $\overline{S}_3$ & NS & $0.0422$ & $0.3589$ & $0.2022$ & $-0.0302$ & $1.57\times 10^{-3}$ & 1.4 \\
\rowcolor{gray!15} &  & QS & $-0.1423$ & $0.6169$ & $0.0806$ & $-3.70\times 10^{-3}$ & $-4.77\times 10^{-4}$ & 0.3 \\
\rowcolor{gray!15} &  & NS \& QS & $0.0905$ & $0.2246$ & $0.3189$ & $-0.0664$ & $5.29\times 10^{-3}$ & 2.7 \\
\hline
$\overline{M}_2$ & $\overline{M}_4$ & NS & $0.1002$ & $0.1056$ & $0.1097$ & $-0.0141$ & $6.90\times 10^{-4}$ & 2.5 \\
 &  & QS & $-0.3410$ & $0.5105$ & $-0.0184$ & $4.28\times 10^{-3}$ & $-2.95\times 10^{-4}$ & 0.4 \\
 &  & NS \& QS & $0.1810$ & $-0.0389$ & $0.1913$ & $-0.0306$ & $1.82\times 10^{-3}$ & 4.4 \\
\hline
\rowcolor{gray!15}$\overline{\lambda}_2$ & $\overline{S}_3$ & NS & $-1.135$ & $4.039$ & $-1.043$ & $0.3227$ & $-0.0316$ & 6.7 \\
\rowcolor{gray!15} &  & QS & $-2.219$ & $5.627$ & $-1.834$ & $0.4940$ & $-0.0442$ & 1.7 \\
\rowcolor{gray!15} &  & NS \& QS & $-0.8878$ & $3.340$ & $-0.4118$ & $0.1112$ & $-7.40\times 10^{-3}$ & 10.2 \\
\hline\hline
\end{NiceTabular}
\end{table*}